\PassOptionsToPackage{american}{babel}
\documentclass[journal]{IEEEtran}

\usepackage[
    colorlinks=true,
    linkcolor=blue,
    citecolor=blue,
    urlcolor=blue,
    bookmarks
]{hyperref}
\usepackage{pgfplots}
\usepackage{multirow}
\usepackage{graphicx}
\usepackage{algorithm}
\usepackage{algpseudocode}
\usepackage{enumitem}
\usetikzlibrary{shapes.multipart,intersections}
\usepackage{cite}
\usepackage{amsmath,amssymb,amsfonts,amsthm,steinmetz}
\usepackage{mathrsfs}  
\usepackage{textcomp}
\usepackage{acronym}
\usepackage{xcolor}
\usepackage{upgreek,xspace}
\usepackage{array}
\usepackage{tikz}
\usetikzlibrary{calc}
\makeatletter
\newcommand{\gettikzxy}[3]{%
  \tikz@scan@one@point\pgfutil@firstofone#1\relax
  \edef#2{\the\pgf@x}%
  \edef#3{\the\pgf@y}%
}
\makeatother

\usepackage{comment}

\usepackage[draft]{todonotes}   
\usepackage[T1]{fontenc}

\usepackage{esvect}

\usepackage{times}
\usepackage{bm}
\usepackage{stmaryrd}
\usepackage{babel}
\usepackage{graphics, graphicx}
\usepackage{gensymb}
\usepackage{cite}
\usepackage{enumitem}
\usepackage{url}

\usepackage[all=normal,paragraphs=normal,floats=normal,mathspacing=normal,wordspacing=normal,charwidths=normal,mathdisplays=normal,leading=tight]{savetrees}

\addto\captionsamerican{}
\hypersetup{
  pdftitle={Virtual VNA 4.0: DUT-Aware Multiport Antenna Characterization With a Tunable Load Network and Fisher-Information-Based Measurement Design},
  pdfauthor={Mohamed R\"as\"anen, Jean Tapie, Juha Ala-Laurinaho, Ville Viikari, Philipp del Hougne},
  pdfsubject={Complete manuscript draft for IEEE Transactions on Instrumentation and Measurement},
  pdfkeywords={Virtual VNA, antenna array characterization, coupled loads, Fisher information, measurement design, scattering matrix estimation, total active reflection coefficient, tunable load network}
}

\begin{document}

\title{Virtual VNA 4.0: DUT-Aware Multiport Antenna Characterization With a Tunable Load Network and Fisher-Information-Based Measurement Design}

\author{Mohamed~R\"as\"anen, Jean~Tapie,~\IEEEmembership{Graduate Student Member,~IEEE}, Juha~Ala-Laurinaho,\\
Ville~Viikari,~\IEEEmembership{Senior Member,~IEEE}, and Philipp~del~Hougne,~\IEEEmembership{Member,~IEEE}
\thanks{M.~R\"as\"anen, J.~Ala-Laurinaho, V.~Viikari, and P.~del~Hougne are with the Department of Electronics and Nanoengineering, Aalto University, 00076 Espoo, Finland. J.~Tapie and P.~del~Hougne are with Univ Rennes, CNRS, IETR - UMR 6164, F-35000, Rennes, France (e-mail: mohamed.rasanen@aalto.fi; jean.tapie@univ-rennes.fr; juha.ala-laurinaho@aalto.fi; ville.viikari@aalto.fi; philipp.del-hougne@univ-rennes.fr).}
\thanks{\textit{(Corresponding Author: Philipp del Hougne.)}}
\thanks{M.~R\"as\"anen and J.~Tapie contributed equally to this work.}
\thanks{This work was supported in part by the Nokia Foundation (project 20260028), the Helsingin Puhelinyhdistys (HPY) Research Foundation, the Research Council of Finland (Grant 371367), Business Finland through the RF ECO3 project (5665/31/2024), the ANR France 2030 program (project ANR-22-PEFT-0005), the ANR PRCI program (project ANR-22-CE93-0010), the French Defense Innovation Agency (project 2024600), the European Union's European Regional Development Fund, the French region of Brittany and Rennes Métropole through the contrats de plan État-Région program (projects ``SOPHIE/STIC \& Ondes'' and ``CyMoCoD'').}
}

\maketitle

\begin{abstract}
Characterizing a multiport device under test (DUT) with a vector network analyzer (VNA) that has fewer ports conventionally requires repeated manual reconnections. The Virtual VNA (V2NA) estimates the full scattering matrix of a DUT using a characterized tunable load network {\color{black}(TLN)} while keeping all connections to the DUT fixed throughout acquisition. We introduce the Virtual VNA~4.0 with four signal-processing advances: design of the DUT--V2NA connection pattern based on Fisher information, monitoring and compensation of VNA drift, weighting of the measured VNA scattering coefficients by their estimated error variances, and {\color{black}initialization} {\color{black}from} {\color{black}measurements} {\color{black}with} {\color{black}structured} {\color{black}TLN} {\color{black}configurations} {\color{black}and} {\color{black}estimates} {\color{black}at} {\color{black}neighboring} {\color{black}frequencies} followed by damped Gauss--Newton refinement. We demonstrate {\color{black}our Virtual VNA~4.0 technique on two modern antenna arrays} for satellite ground-station reception, {\color{black}estimating their full 16- and 20-port S-band scattering matrices with a four-port VNA without any manual reconnections.} At 2.245~GHz, we predict the total active reflection coefficient with a root mean square error below 0.10~dB for both arrays.
\end{abstract}


\section{Introduction}
\label{sec:introduction}

\begin{figure*}[!t]
\centering
\includegraphics[width=\textwidth]{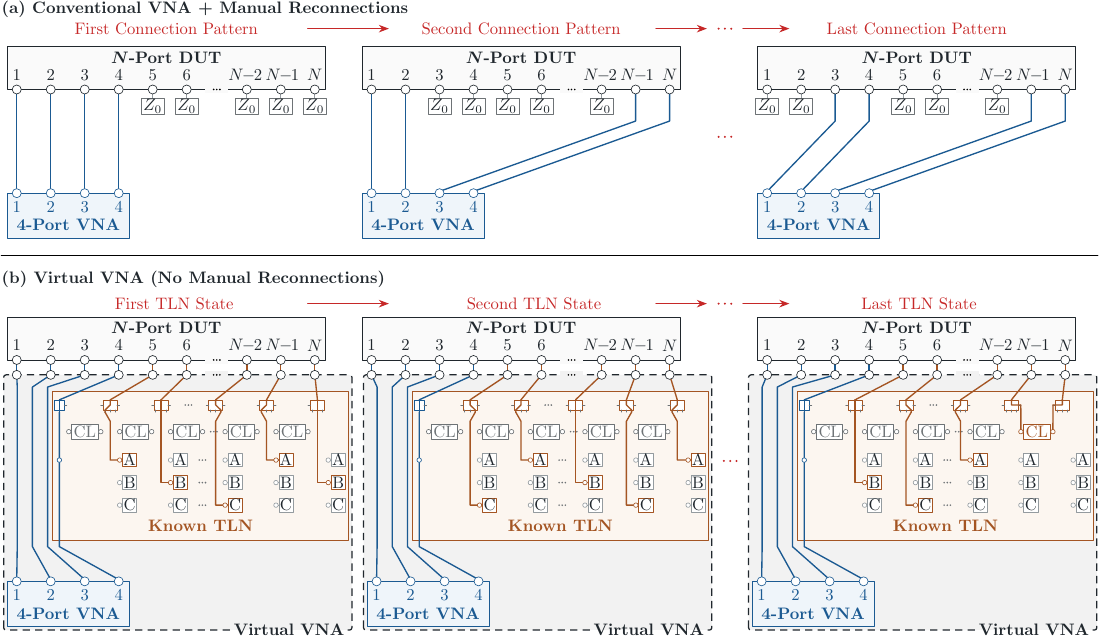}
\addtolength{\abovecaptionskip}{-4pt}
\caption{Illustrative schematics for characterizing an $N$-Port DUT using a 4-Port VNA. (a) The conventional approach requires manual reconnections of the VNA cables and matched loads $Z_0$ between different DUT--VNA connection patterns. (b) The Virtual VNA augments the physical VNA with $N-4$ ``virtual'' ports realized by a characterized tunable load network (TLN). Each ``virtual'' port connects to a switch that either terminates it with one of several individual loads (A--C in this schematic) or connects it to one terminal of a coupled load (CL) shared with a neighboring DUT port. The Virtual VNA operates with a fixed physical connection pattern (i.e., without any manual reconnection) and reconstructs the DUT's full scattering matrix from measurements acquired for different TLN states.}
\label{fig:principle-comparison}
\end{figure*}

Modern antenna systems evolve toward using increasingly large numbers of ports to support advanced beamforming for wireless communications and sensing~\cite{Liu2022ISAC,Lu2014MassiveMIMO}. The scattering of waves at the ports of an antenna system is characterized by its scattering matrix. Precise knowledge of a fabricated antenna system's scattering matrix is important for antenna and wireless system engineers to (i)~assess the isolation between antenna ports, (ii)~assess the total power reflected at the antenna ports for a prescribed excitation~\cite{Manteghi2005MultiportTARC,FritzAndrade2020CorrectTARC}, (iii)~design matching networks, (iv)~apply beamforming algorithms that account for mutual coupling, and (v)~assess correlations between the thermal noise waves generated by the antenna system~\cite{Wedge1991NoiseWaves,Craeye2005ThermalNoise}. Conventionally, one obtains a multiport antenna's scattering matrix with a vector network analyzer (VNA), using single-mode transmission lines, typically coaxial cables, to connect the VNA's ports to the antenna system's ports.

When a VNA has fewer ports than the device under test (DUT), a conventional measurement of the DUT's full scattering matrix requires connecting the VNA successively to subsets of DUT ports and terminating the remaining DUT ports with matched loads, as illustrated in Fig.~\ref{fig:principle-comparison}(a). Covering designs and their complementary Tur\'an systems give the minimum number of DUT--VNA connection patterns needed to measure every port pair in that way~\cite{Chien2023Covering}.\footnote{In Appendix~\ref{app:ground-truth}, we show how the order of these patterns affects the number of cable moves and how choosing the patterns and their order jointly can reduce that number.} Each change of pattern requires the operator to move VNA cables and matched loads. The operator must therefore intervene repeatedly throughout the measurement. Every reconnection creates an opportunity for a connection error and can change the position or bend of the VNA cables, potentially reducing measurement accuracy. A switch matrix can automate the required routing if its available connection patterns permit measurement of every DUT scattering coefficient. However, such switch-matrix hardware is costly, and calibrating its signal paths requires considerable effort~\cite{CMT2023Multiport}. For example, the full 16-port scattering matrix of the S-band ports of Prototype~1 considered below was measured with a two-port VNA in~\cite{Rasanen2026Prototype1}, requiring 119 changes of the DUT--VNA connection pattern after the initial hookup. The acquisition took roughly 2~h 40~min. The procedure is tedious because the operator must frequently intervene manually between successive acquisitions, which were about 80~seconds apart.

A complementary approach is the Virtual VNA (V2NA) technique illustrated in Fig.~\ref{fig:principle-comparison}(b), which adds ``virtual'' ports to a physical VNA through a specific tunable load network (TLN)~\cite{VirtualVNA1,VirtualVNA2,VirtualVNAAWPL,VirtualVNA3,VirtualVNA31}. Throughout all required measurements, the Virtual VNA technique keeps each DUT port connected to the same physical VNA port or the same ``virtual'' VNA port, such that no manual reconnections are required. The Virtual VNA estimates the DUT's full scattering matrix from the scattering matrices measured at the physical VNA ports for different TLN configurations selected electronically. The Virtual VNA approach builds on decades of research on measurement techniques that use tunable port terminations~{\cite{Garbacz1964Antenna,BauerPenfield1974Unterminating,Mayhan1994Backscatter,Davidovitz1995ThreePort,WiesbeckHeidrich1998Polarimetric,LuChu2000PortReduction,LuChu2003ReducedPort,PfeifferChandrasekhar2005FlipChip,PfeifferSchuster2005Recursive,PfeifferWelch2005Equivalent,ChenChu2007VirtualTermination,Pursula2008Reactive,marrocco2008multiport,Capstick2009Indirect,Bories2010SmallAntennas,Marrocco_RFID_GRID,Marrocco_RFID_GRID2,bjorninen2011wireless,chen2012coupling,chen2012wireless,Denicke2012MIMORFID,Monsalve2013Multiport,LinChu2015OnePort,akbar2015rfid,VanDenBiggelaar2020Contactless,Sahin2022Noncontact,Kruglov2024DBand,vena2024backscatter,ShilinkovMaaskant2024Backscatter,skrobacz2024new,barbot2025differential,WirelessMultiportSensing,barbot2025general,barbotAutoTune,delHougne2026LowComplexitySensing,delHougne2026RISAidedSensing}} (see~\cite[Sec.~II]{VirtualVNA3} for a detailed discussion of the relation between the Virtual VNA and prior work). Recent related studies use the same underlying multiport-network model for programmable electromagnetic systems, but accept ambiguities in the estimated model parameters when these leave predictions of end-to-end measurable quantities unchanged~\cite{Sol2024Frugal,delHougne2025BDRISDiagonal,delHougne2025MultiBitRIS,delHougne2026SegmentedRIS,delHougne2026ReducedRankRIS,Tapie2026DMAEstimation,Tapie2026TensorDMA}. The Virtual VNA technique progressed from estimating reciprocal scattering matrices subject to sign ambiguities~\cite{VirtualVNA1}, via ambiguity removal using coupled loads~\cite{VirtualVNA2} and extension to nonreciprocal DUTs~\cite{VirtualVNA3}, to estimation for nonreciprocal DUTs using noncoherent detection~\cite{VirtualVNA31}; in parallel, a low-cost modular printed circuit board (PCB) implementation of the required TLN was proposed~\cite{VirtualVNAAWPL}. Yet, the Virtual VNA demonstrations reported in~\cite{VirtualVNA1,VirtualVNA2,VirtualVNAAWPL,VirtualVNA3,VirtualVNA31} are limited to eight-port proof-of-concept DUTs at frequencies below 1~GHz. An application to a modern antenna array with twice as many ports or more, such as the array in~\cite{Rasanen2026Prototype1}, would directly demonstrate the technique's practical value, but has yet to be reported. Existing studies also lack an information-theoretic framework for a principled choice of the connection pattern between DUT ports and physical or ``virtual'' VNA ports. In addition, existing protocols are vulnerable to drift during the required measurement sequence, such as thermal drift of the VNA.

In this work, we present the upgraded Virtual VNA 4.0 technique with four distinct signal-processing advances and apply it to two modern antenna arrays, thereby providing direct evidence of its value for practically relevant antenna array characterization. Our contributions are summarized as follows:

\begin{enumerate}
\clubpenalties 3 10000 10000 0\relax
\item \emph{Fisher information (FI)-based optimization of the DUT--V2NA connection pattern:} We introduce an information-theoretic framework for optimizing the DUT--VNA connection pattern, guided by a Cram\'er--Rao lower bound on the expected squared Frobenius norm of the error in the estimated DUT scattering matrix. We compute this bound from FI, evaluated using a nominal DUT scattering matrix from a full-wave simulation of the DUT.
\item \emph{Drift monitoring and compensation:} We develop a protocol for monitoring and compensating VNA drift using repeated measurements of selected TLN configurations interleaved with the main acquisition.
\item \emph{Measurement weighting:} We give less weight to more error-prone measured scattering coefficients when estimating the DUT's scattering matrix. We estimate these weights from the monitoring measurements also used for drift compensation.
\item \emph{Informed initialization and refinement:} To reduce the risk of convergence to poor local minima, we adapt earlier closed-form virtual VNA techniques for estimating the DUT scattering matrix~\cite{VirtualVNA1,VirtualVNA2} to initialize a damped Gauss--Newton algorithm that refines the estimate. {\color{black}Since the scattering coefficients at neighboring frequency points are correlated, we obtain an additional initial estimate of the DUT scattering matrix from estimates at neighboring frequency points.}
\item \emph{S-band experimental validation on multiport antenna systems for satellite communications:} We experimentally validate the virtual VNA~4.0 by estimating the full 16- and 20-port S-band scattering matrices of two modern antenna arrays designed for satellite ground-station reception~\cite{Rasanen2026Prototype1,RasanenPrototype2TBD} with a four-port VNA; we also evaluate the total active reflection coefficient (TARC) for each array based on its estimated scattering matrix.
\end{enumerate}

\emph{Organization:} In Sec.~\ref{sec:system_model}, we formulate the system model and the estimation problem for the DUT's scattering matrix. In Sec.~\ref{sec:methodology}, we present our methods for the FI-based design of the DUT--V2NA connection pattern and the estimation of the DUT's scattering matrix. In Sec.~\ref{sec:pcb}, we describe our PCB-based TLN design and its characterization. In Sec.~\ref{sec:experiments}, we report our experimental validation of the Virtual VNA~4.0 by applying the technique to two S-band antenna arrays with 16 and 20 ports, respectively, using a four-port VNA. In Sec.~\ref{sec:conclusion}, we conclude. In Appendix~\ref{app:ground-truth}, we detail our ground-truth measurement protocol. In Appendix~\ref{app:fi_jacobian}, we detail our analytical evaluation of the Jacobian required to evaluate the FI.

\emph{Notation:} We denote the imaginary unit by $\jmath=\sqrt{-1}$. We denote the ordinary transpose, conjugate transpose, and entrywise complex conjugation by $ {}^{\mathsf T}$, $ {}^\dagger$, and $ {}^*$, respectively. We denote the real and imaginary parts by $\Re(\cdot)$ and $\Im(\cdot)$, respectively, and apply these operators entrywise to vectors and matrices. We denote the $N\times N$ identity matrix by $\mathbf I_N$. $[\mathbf S]_{ij}$ denotes the $(i,j)$th entry of $\mathbf S$. For a matrix $\mathbf X$ and index sets $\mathcal U$ and $\mathcal V$, we denote by $\mathbf X_{\mathcal U\mathcal V}$ the submatrix with row indices in $\mathcal U$ and column indices in $\mathcal V$. We use $|z|$ for the modulus of a complex scalar $z$ and $|\mathcal B|$ for the cardinality of $\mathcal B$. We write $\lVert\cdot\rVert_2$ and $\lVert\cdot\rVert_{\mathrm F}$ for the Euclidean vector norm and Frobenius matrix norm, respectively, and $\operatorname{tr}(\cdot)$ for the trace. For Hermitian matrices of the same size, $\mathbf X\preceq\mathbf Y$ means that $\mathbf Y-\mathbf X$ is positive semidefinite.

\section{Problem Formulation}
\label{sec:system_model}

We first describe the DUT and the known TLN in Sec.~\ref{subsec:network_model}. We then specify the measurements and the unknown DUT scattering coefficients to be estimated in Sec.~\ref{subsec:inverse_problem}.

\subsection{DUT and Known TLN}
\label{subsec:network_model}

We consider a linear, passive, reciprocal, time-invariant DUT with $N$ lumped ports. At a given frequency, we denote the DUT's unknown scattering matrix by $\mathbf S\in\mathbb C^{N\times N}$. We use power waves with a common reference impedance $Z_0\in\mathbb R_{>0}$, so that the squared magnitudes of incident and outgoing wave amplitudes give the corresponding powers~\cite{Kurokawa1965PowerWaves}. Reciprocity and passivity imply $\mathbf S=\mathbf S^{\mathsf T}$ and $\mathbf S^\dagger\mathbf S\preceq\mathbf I_N$, respectively.

We partition the DUT ports into $N_{\mathrm A}$ accessible ports and $N_{\mathrm S}=N-N_{\mathrm A}$ ``not-directly-accessible'' (NDA) ports, with $1<N_{\mathrm A}<N$. Following the definition of NDA introduced in~\cite{VirtualVNA1}, we treat the NDA ports as not directly accessible to the VNA: we prohibit direct connections between the DUT's NDA ports and the VNA. We denote the sets of accessible and NDA DUT port indices by $\mathcal A$ and $\mathcal S$, respectively. As shown in Fig.~\ref{fig:principle-comparison}(b), we connect the accessible ports to the VNA and the NDA ports to a TLN. We keep the connections between the DUT and VNA, as well as those between the DUT and TLN, fixed; we change only the TLN configuration electronically. We connect one accessible DUT port, indexed by $p_0\in\mathcal A$ ($p_0=4$ in Fig.~\ref{fig:principle-comparison}(b)), to the last VNA port through the TLN.

The TLN allows us to terminate each NDA port with one of at least two distinct individual loads or with a coupled load that provides nonzero transmission between neighboring TLN ports. Because we route the accessible port $p_0$ to the VNA through the TLN, we can also connect it to an NDA port via a coupled load, as seen in Fig.~\ref{fig:principle-comparison}(b). For $N_{\mathrm S}>1$, two individual loads can suffice when coupled loads provide additional distinct effective terminations of the NDA ports~\cite{WirelessMultiportSensing}; however, the Virtual VNA is typically implemented with at least three distinct individual loads per NDA port in addition to the coupled loads~\cite{VirtualVNA2,VirtualVNAAWPL}.

Before runtime, we measure the reflection coefficients of the individual loads at each TLN port and the full $2\times2$ scattering matrices of the coupled loads, including the connecting cables up to the DUT reference planes. We assume that the measured scattering characteristics of each load are known, remain fixed during acquisition, and do not depend on the terminations at NDA ports not connected to that load. Moreover, we calibrate the VNA to the DUT reference planes, including the path through the TLN for the last VNA port.

\subsection{Measurements and DUT Estimation}
\label{subsec:inverse_problem}

For each TLN configuration $\nu$, we measure the scattering matrix of the interconnected DUT and TLN at the VNA ports connected to the DUT. We denote the DUT port indices accessible to the VNA in configuration $\nu$ by $\mathcal A_{\nu}$ and those terminated by the TLN by $\mathcal S_{\nu}$. The sets $\mathcal A_{\nu}$ and $\mathcal S_{\nu}$ equal $\mathcal A$ and $\mathcal S$, respectively, except when a coupled load terminates port $p_0$; in that case, $\mathcal A_{\nu}=\mathcal A\setminus\{p_0\}$ and $\mathcal S_{\nu}=\mathcal S\cup\{p_0\}$.

The measured TLN characteristics determine the known load matrix $\mathbf S_{\mathrm L,\nu}\in\mathbb C^{|\mathcal S_{\nu}|\times|\mathcal S_{\nu}|}$ for each configuration. The prediction $\boldsymbol{\Omega}_{\nu}\in\mathbb C^{|\mathcal A_{\nu}|\times|\mathcal A_{\nu}|}$ for the scattering matrix measured at the calibrated VNA ports depends on both $\mathbf S$ and $\mathbf S_{\mathrm L,\nu}$ and is given by standard multiport network theory (MNT) as~\cite{VirtualVNA2}
\begin{equation}
\begin{split}
&\boldsymbol{\Omega}_{\nu}(\mathbf S,\mathbf S_{\mathrm L,\nu})=\\
&\mathbf S_{\mathcal A_{\nu}\mathcal A_{\nu}}+\mathbf S_{\mathcal A_{\nu}\mathcal S_{\nu}}\left(\mathbf I_{|\mathcal S_{\nu}|}-\mathbf S_{\mathrm L,\nu}\mathbf S_{\mathcal S_{\nu}\mathcal S_{\nu}}\right)^{-1}\mathbf S_{\mathrm L,\nu}\mathbf S_{\mathcal S_{\nu}\mathcal A_{\nu}}.
\end{split}
\label{eq:forward_model}
\end{equation}
We use consistent port ordering throughout and assume that the required matrix inverse in \eqref{eq:forward_model} exists. The MNT-based expression in \eqref{eq:forward_model} self-consistently accounts for repeated reflections between the DUT and TLN through the matrix inverse.\footnote{With $\mathbf Q_{\nu}=\mathbf S_{\mathrm L,\nu}\mathbf S_{\mathcal S_{\nu}\mathcal S_{\nu}}$, the Neumann expansion $(\mathbf I_{|\mathcal S_{\nu}|}-\mathbf Q_{\nu})^{-1}=\sum_{k=0}^{\infty}\mathbf Q_{\nu}^k$ converges when every eigenvalue of $\mathbf Q_{\nu}$ has modulus below one (which typically holds because the DUT and the TLN are usually both lossy and passive). The factor $\mathbf Q_{\nu}^k$ represents the contributions from all paths with $k$ additional round trips between the DUT and TLN after the first interaction with the TLN.}

Our inverse problem is to recover the $N(N+1)/2$ independent complex entries of the DUT's full scattering matrix $\mathbf S$ from the known load matrices $\mathbf S_{\mathrm L,\nu}$ and the measured responses of the interconnected DUT and TLN.

\section{\texorpdfstring{Measurement Design and\\Reconstruction Methodology}{Measurement Design and Reconstruction Methodology}}
\label{sec:methodology}

\begin{figure}[!t]
\centering
\includegraphics[scale=0.99629]{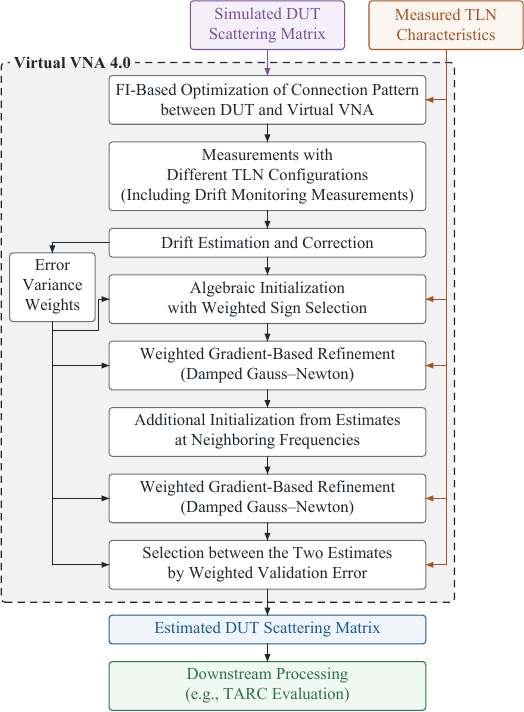}
\caption{Virtual VNA~4.0 workflow.}
\label{fig:virtual-vna-workflow}
\end{figure}

In this section, we first describe how we select the DUT--V2NA connection pattern using FI, a nominal DUT scattering matrix, and measured TLN characteristics in Sec.~\ref{subsec:fisher_design}. We then explain, in Sec.~\ref{subsec:drift}, how we use monitoring measurements to compensate VNA drift and, in Sec.~\ref{subsec:weighting}, how we assign weights to the measured VNA scattering coefficients when estimating the DUT scattering matrix. Finally, in Sec.~\ref{subsec:initialization}, we describe our initialization from measurements with structured TLN {\color{black}configurations,} our subsequent damped Gauss--Newton {\color{black}refinement,} {\color{black}and} {\color{black}an} {\color{black}additional} {\color{black}initialization} {\color{black}obtained from estimates at neighboring frequency points.} Our workflow is summarized in Fig.~\ref{fig:virtual-vna-workflow}.

\subsection{Design of the DUT-V2NA Connection Pattern}
\label{subsec:fisher_design}

The DUT--V2NA connection pattern influences how changes in the DUT's scattering coefficients appear in the VNA measurements. For example, if an NDA port couples weakly to the accessible ports, changing the termination of that NDA port can produce changes in the measured scattering matrix that are difficult to distinguish from measurement noise. The effect of noise can then be amplified in the estimation of the DUT's scattering coefficients associated with that NDA port. The DUT--V2NA connection pattern determines which DUT ports are accessible and which are NDA, as well as which pairs of DUT ports we can connect through the TLN's coupled loads.

In our earlier study~\cite{VirtualVNAAWPL}, we compared several DUT--V2NA connection patterns in terms of reconstruction accuracy, but we did not optimize the choice of pattern. In the present work, we seek a principled approach to optimizing the DUT--V2NA connection pattern before acquisition. Our guiding idea is to choose a DUT--V2NA connection for which small differences between candidate DUT scattering matrices produce differences in the predicted VNA measurements that are large relative to measurement noise. FI is ideally suited to quantify this local distinguishability because, under the assumed Gaussian noise model, it is constructed from products of derivatives of the predicted VNA measurements with respect to the unknown DUT scattering coefficients (weighted by the inverse covariance of measurement noise). More specifically, we construct a criterion for the design of the DUT--V2NA connection pattern based on the Cram\'er--Rao bound. When the Fisher information matrix (FIM) is nonsingular, its inverse gives the Cram\'er--Rao bound on the covariance of unbiased estimates of the DUT's scattering coefficients under the assumed noise model~\cite{delHougne2026ProgrammableEIT}.

Recent theoretical studies of reconfigurable microwave systems have combined FI with MNT models in the context of localization and sensing with reconfigurable intelligent surfaces~\cite{Fadakar2025CouplingLocalization,Wijekoon2026CoupledFisher} and reconfigurable antennas~\cite{Han2026AngularSensing}. In these studies, the choice of system ports terminated by tunable loads is fixed. In contrast, the goal of our FI-based optimization is to determine which DUT ports we should terminate with the TLN and, more specifically, to select a permutation $\pi$ that assigns each of the DUT's $N$ ports to a specific port of the V2NA. {\color{black}We apply the selected patterns in our experiments; moreover, in Fig.~\ref{fig:fi-connection-comparison}, we numerically compare the FI-optimized patterns with alternative patterns using measured DUT and TLN characteristics.} {\color{black}More broadly, FI-based system design has recently also been explored in optical metrology, sensing, and imaging~\cite{Bouchet2021MaximumInformation,GutierrezCuevas2024TensorWavefront,Feldman2025FourierScatterometry,Feldman2026WavefrontSelective,Verreussel2026Multiparameter,Kienesberger2026MetaImagers}; the design choices in those studies concerned the illumination fields, the detection methods, or the photonic structures themselves, whereas we optimize the DUT--V2NA connection pattern to estimate the DUT's full scattering matrix.}

The FI depends on the DUT's scattering matrix through the derivatives of the MNT forward model in (\ref{eq:forward_model}), so our design of the DUT--V2NA connection pattern requires approximate knowledge of the DUT's scattering matrix. For the characterization of antenna arrays considered in the present work, electromagnetic simulations performed during the design of the antenna array provide a nominal DUT scattering matrix. Fabrication inaccuracies can change the complex scattering coefficients, and measurements thus remain necessary to determine the prototype's actual scattering matrix. Nevertheless, if these deviations approximately preserve which pairs of DUT ports couple strongly or weakly, the DUT's scattering matrix obtained from electromagnetic simulation can still provide useful guidance for choosing a DUT--V2NA connection pattern. To account for possible fabrication inaccuracies, we also evaluate candidate connection patterns using passive reciprocal perturbations of the nominal DUT scattering matrix, as detailed below.

For a given DUT scattering matrix, we evaluate each candidate DUT--V2NA connection pattern using a score $U(\pi)$ {\color{black}that} rewards a smaller Cram\'er--Rao lower bound on the expected squared Frobenius norm of the difference between the estimated and true DUT scattering matrices. The final objective $\mathit{\Psi}(\pi)$ combines the mean and lowest values of $U(\pi)$ across the nominal and perturbed DUT scattering matrices. Below, we first discuss the Jacobian and FIM needed to calculate the error bound, then define the ensemble {\color{black}objective} and permutation search.

\emph{Jacobian of the independent measured scattering coefficients:} To evaluate the Cram\'er--Rao bound, we need the Jacobian of the MNT predictions for the independent measured scattering coefficients with respect to the independent DUT scattering coefficients. MNT allows us to partition a microwave system into a network and its terminating network. Earlier studies derived analytical Jacobians of MNT responses with respect to the parameters of the terminating network~\cite{delHougne2026LowComplexitySensing,delHougne2026BackscatterEEMDOFs,Dardari2026Controllability,delHougne2026RISAidedSensing,AbrardoGarulli2026Stacking}. Here, we differentiate the MNT predictions for the independent measured scattering coefficients with respect to the independent DUT scattering coefficients, holding the known TLN characteristics fixed. We use the resulting Jacobian in an FI-based criterion to design the DUT--V2NA connection pattern.

We evaluate the MNT forward model at a chosen frequency using the measured TLN characterization available before acquisition. Because the DUT is reciprocal, we collect the $\theta=N(N+1)/2$ independent complex entries of $\mathbf S$ into $\mathbf s\in\mathbb C^\theta$ by taking the upper-triangular entries, including the diagonal. For a candidate permutation $\pi$ and TLN configuration $\nu$, the MNT prediction $\boldsymbol\Omega_\nu$ for the measured scattering matrix is also symmetric because the DUT and TLN are reciprocal. We therefore collect its upper-triangular entries, including the diagonal, into $\boldsymbol\omega_{\pi,\nu}(\mathbf s)\in\mathbb C^{\xi_\nu}$, using the prediction in (\ref{eq:forward_model}). $\boldsymbol\omega_{\pi,\nu}$ thus contains the predictions for the independent measured scattering coefficients under reciprocity. We define the Jacobian relevant to our problem as
\begin{equation}
\mathbf J_{\pi,\nu}\triangleq\frac{\partial\boldsymbol\omega_{\pi,\nu}}{\partial\mathbf s}\in\mathbb C^{\xi_\nu\times\theta},
\label{eq:fi_jacobian_definition}
\end{equation}
where $\xi_\nu\triangleq|\mathcal A_\nu|(|\mathcal A_\nu|+1)/2$ is the number of independent measured scattering coefficients. Each row corresponds to an entry of $\boldsymbol\omega_{\pi,\nu}$ and each column to an entry of $\mathbf s$. In Appendix~\ref{app:fi_jacobian}, we provide the analytical expression of $\mathbf J_{\pi,\nu}$ as well as its derivation from (\ref{eq:forward_model}).

\emph{FIM and error bound:} We now calculate the FIM to obtain a lower bound on the covariance of an unbiased estimate of $\mathbf s$. The FIM is the expected outer product of the gradient of the logarithm of the measurement probability density with respect to the real and imaginary parts of $\mathbf s$~\cite[Chs.~3 and~15]{Kay1993Estimation}. We take the expectation over measurement noise at the DUT scattering matrix under consideration. We model each measured upper-triangular scattering coefficient as its prediction from (\ref{eq:forward_model}) plus independent circular complex Gaussian noise with zero mean. For each candidate DUT scattering matrix and permutation, we assign the real and imaginary parts of each noise sample equal variances of $\sigma_\pi^2/2$, so the variance of the complex-valued noise is $\sigma_\pi^2$. We set $\sigma_\pi^2=P_\pi/\rho$, where $\rho$ is the assumed signal-to-noise ratio (SNR, in linear units) and $P_\pi$ is the mean squared magnitude over all entries of $\boldsymbol\omega_{\pi,\nu}$ across a fixed sequence of random TLN configurations. We hold this variance fixed when differentiating with respect to $\mathbf s$.

Our technique for estimating the DUT scattering matrix uses a combination of structured and random TLN configurations, as detailed in Sec.~\ref{subsec:initialization}. Consequently, we evaluate the FIM using both sets of TLN configurations. The set $\mathcal C_{\mathrm{str}}$ contains the indices $\nu$ of the structured TLN configurations, and $\mathcal C_{\mathrm{rnd}}$ contains those of the fixed sequence of random TLN configurations. Writing $\mathcal C\triangleq\mathcal C_{\mathrm{str}}\cup\mathcal C_{\mathrm{rnd}}$, we number the corresponding TLN configurations from $1$ to $|\mathcal C|$ and stack the Jacobians from (\ref{eq:fi_jacobian_definition}) as
\begin{equation}
\mathbf J_\pi\triangleq\left[\mathbf J_{\pi,1}^{\mathsf T}\ \mathbf J_{\pi,2}^{\mathsf T}\ \cdots\ \mathbf J_{\pi,|\mathcal C|}^{\mathsf T}\right]^{\mathsf T}\in\mathbb C^{u\times\theta},
\label{eq:fi_stacked_jacobian}
\end{equation}
where $u\triangleq\sum_{\nu\in\mathcal C}|\mathcal A_\nu|(|\mathcal A_\nu|+1)/2$. We now calculate the FIM from $\mathbf J_\pi$ under the assumed Gaussian noise model. We first form an auxiliary matrix:
\begin{equation}
\mathbf G(\pi)\triangleq\frac{1}{\sigma_\pi^2}\mathbf J_\pi^\dagger\mathbf J_\pi=\frac{1}{\sigma_\pi^2}\sum_{\nu\in\mathcal C}\mathbf J_{\pi,\nu}^\dagger\mathbf J_{\pi,\nu}\in\mathbb C^{\theta\times\theta}.
\label{eq:fi_complex_information}
\end{equation}
With the real parts of $\mathbf s$ ordered before its imaginary parts, we then calculate the FIM assuming complex Gaussian measurement noise~\cite[Chs.~3 and~15]{Kay1993Estimation}:
\begin{equation}
\mathbf F(\pi)\triangleq 2\begin{bmatrix}
\Re\mathbf G(\pi)&-\Im\mathbf G(\pi)\\
\Im\mathbf G(\pi)&\Re\mathbf G(\pi)
\end{bmatrix}\in\mathbb R^{2\theta\times2\theta}.
\label{eq:fi_real_representation}
\end{equation}

Under the assumed noise model, $\mathbf G(\pi)^{-1}$ gives the Cram\'er--Rao covariance bound for unbiased estimates of $\mathbf s$, provided that $\mathbf G(\pi)$ is nonsingular~\cite[Ch.~15]{Kay1993Estimation}. Since we ultimately seek to estimate $\mathbf S$, we account for its symmetry due to reciprocity by using $\operatorname{tr}(\mathbf W\mathbf G(\pi)^{-1})$ as the bound on the expected squared Frobenius norm of the error in $\mathbf S$. The diagonal entries of $\mathbf W$ are one for reflection coefficients and two for transmission coefficients.

\emph{Score $U(\pi)$:} {\color{black}Given a candidate DUT scattering matrix $\mathbf S$, we define the following score:}
{\color{black}\begin{equation}
U(\pi)=10\log_{10}\left(\frac{\lVert\mathbf S\rVert_{\mathrm F}^2}{\operatorname{tr}(\mathbf W\mathbf G(\pi)^{-1})}\right).
\label{eq:fi_design_score}
\end{equation}}%
\noindent{\color{black}Since $\mathbf G(\pi)$ is proportional to $\rho$, changing the assumed SNR adds the same constant to every $U(\pi)$, so it does not change the selected DUT--V2NA connection pattern.}{\color{black}\footnote{{\color{black}{\color{black}Our closed-form initialization (see Sec.~\ref{subsec:initialization} for details) resolves} the signs of rows and corresponding columns associated with NDA ports using coupled-load measurements~\cite{VirtualVNA2}. Since noise can hinder the correct choice of these signs, we tested a penalty for insufficient separation between the VNA scattering coefficients predicted for alternative sign choices. However, for both considered prototypes, the retained DUT--V2NA connection pattern had zero penalty for the nominal DUT scattering matrix and all its perturbed versions. The searches with and without the sign penalty retained the same pattern for each prototype.}}}

\emph{Ensemble of DUT scattering matrices:} To form $\mathit{\Psi}(\pi)$, we evaluate $U(\pi)$ for $N_{\mathrm{ens}}$ DUT scattering matrices $\mathbf S_\kappa$: the nominal DUT scattering matrix obtained from a full-wave simulation, indexed by $\kappa=0$, and $N_{\mathrm{ens}}-1$ passive reciprocal DUT scattering matrices generated by perturbing $\mathbf S_0$. We represent uncertainty in $\mathbf S_0$ with two heuristic perturbation matrices that both preserve reciprocity: the first allows general symmetric changes in the scattering coefficients, and the second correlates changes involving a common DUT port. To generate a perturbed DUT scattering matrix, we draw a matrix $\boldsymbol\Upsilon\in\mathbb C^{N\times N}$ and an $N$-component complex vector $\boldsymbol\xi$, with all real and imaginary components independent standard normal variables. We form the first perturbation matrix as $(\boldsymbol\Upsilon+\boldsymbol\Upsilon^{\mathsf T})/2$. For the second perturbation matrix, we add two copies of $\mathbf S_0$: one with each row $i$ multiplied by $\xi_i$, and one with each column $j$ multiplied by $\xi_j$. Their sum's $(i,j)$th entry is $(\xi_i+\xi_j)[\mathbf S_0]_{ij}$. We normalize the first and second perturbation matrices separately to unit Frobenius norm, add them, and scale the sum so that its Frobenius norm equals a prescribed fraction of $\lVert\mathbf S_0\rVert_{\mathrm F}$. We add this perturbation to $\mathbf S_0$ and, if necessary, scale the resulting matrix to cap its largest singular value at a prescribed value below unity. This construction preserves reciprocity and ensures passivity. We use the same set of perturbed DUT scattering matrices for all candidate DUT--V2NA connection patterns. For each $\mathbf S_\kappa$, we recompute $P_\pi$ from the predictions for the measured scattering coefficients, set $\sigma_\pi^2=P_\pi/\rho$ at the prescribed SNR $\rho$, and calculate $\mathbf G$ using this variance.

\emph{Optimization Objective $\mathit{\Psi}(\pi)$:} With $U_\kappa(\pi)$ denoting the score obtained from (\ref{eq:fi_design_score}) with $\mathbf S=\mathbf S_\kappa$, where $0\leq\kappa<N_{\mathrm{ens}}$, we define our objective:
\begin{equation}
\mathit{\Psi}(\pi)\triangleq{}\frac{\alpha}{N_{\mathrm{ens}}}\left[\sum_{\kappa=0}^{N_{\mathrm{ens}}-1}U_\kappa(\pi)\right] +(1-\alpha)\min_{0\le\kappa<N_{\mathrm{ens}}}U_\kappa(\pi),
\label{eq:fi_ensemble_score}
\end{equation}
where $0\leq\alpha\leq1$ controls the weighting of the mean score and the lowest score among the tested DUT scattering matrices. We seek to maximize $\mathit{\Psi}(\pi)$ over DUT--V2NA connection permutations and formally define an optimal connection pattern $\pi^\star$ as follows:
\begin{equation}
\pi^\star\in\underset{\pi}{\operatorname{arg\,max}}\,\mathit{\Psi}(\pi).
\label{eq:fi_optimal_permutation}
\end{equation}

\emph{Search over DUT--V2NA connection patterns:} Because the DUT--V2NA connection pattern is specified by a permutation $\pi$, its optimization is discrete. We first rank an initial pool of permutations using the nominal score $U_0$. We then refine the finalists by pairwise exchanges of DUT assignments using $\mathit{\Psi}$. Each exchange swaps the V2NA ports assigned to two DUT ports. To reduce dependence on the particular random TLN configurations used during the search, we compare the finalists using (\ref{eq:fi_ensemble_score}) with a separate fixed sequence of random TLN configurations; nonetheless, this search provides no certificate of global optimality.

\subsection{Drift Monitoring and Compensation}
\label{subsec:drift}

As in earlier work on microwave measurements and instrumentation~\cite{Arz2019TraceableCPW,Cho2024ResidualDrift,Braeutigam2009Monitoring,Hess1992SpeedAccuracy}, we base drift monitoring and compensation on repeated reference measurements. We target VNA drift, such as thermal drift, and assume that the DUT scattering matrix, the TLN scattering matrix for each considered configuration, and the propagation conditions in the radio environment remain constant during the entire measurement sequence. We randomly select ten TLN configurations before acquisition and periodically repeat their measurements. Interleaving these monitoring measurements with the main measurements requires no manual intervention. We do not use the monitoring data as observations for the estimation of the DUT's scattering matrix.

We denote by $\mathbf{P}_{\nu h}(f)$ the scattering matrix measured at the observed VNA ports $\mathcal{I}_\nu $ for the $\nu $th TLN configuration at checkpoint $h$ (time $\tau_h$); its value at $\tau_0$ constitutes the reference $\mathbf{R}_\nu (f)\triangleq\mathbf{P}_{\nu 0}(f)$. We represent amplitude and phase changes and additive reflection offsets through the empirical model\footnote{Our drift model in (\ref{eq:drift-monitoring}) does not specify a covariance matrix for the measurement errors. More general descriptions of VNA measurement uncertainty can retain correlations between scattering coefficients and between their real and imaginary components~\cite{Lewandowski2010VNACovariance}.}
\begin{equation}
\mathbf{P}_{\nu h}(f)\approx\mathbf{D}_{\mathcal{I}_\nu }(\tau_h)\mathbf{R}_\nu (f)\mathbf{D}_{\mathcal{I}_\nu }(\tau_h)+\mathbf{B}_{\mathcal{I}_\nu }(f,\tau_h),
\label{eq:drift-monitoring}
\end{equation}
where, for any observed port set $\mathcal{I}$, $\mathbf{D}_{\mathcal{I}}(t)$ and $\mathbf{B}_{\mathcal{I}}(f,t)$ are diagonal correction matrices whose $a$th complex-valued diagonal entries we denote by $\delta_a(t)$ and $\beta_a(f,t)$, respectively, for $a\in\mathcal{I}$. When the $\nu $th TLN configuration uses a coupled load and leaves the last of the $N_{\mathrm A}$ physical VNA ports unobserved, the corresponding $(N_{\mathrm A}-1)$-port correction matrices are principal submatrices of the full $N_{\mathrm A}$-port correction matrices.

We estimate one common set of these correction parameters across all monitoring configurations. We set $\delta_a(\tau_0)\triangleq1$ and $\beta_a(f,\tau_0)\triangleq0$. We assume that $\delta_a$ is frequency-independent over the set $\mathcal{F}$ of measured frequencies. We first estimate these factors from transmissions alone (since in (\ref{eq:drift-monitoring}) the transmission coefficients do not depend on $\beta_a$), pooling the measurements over $\mathcal{F}$. For each $a<b$ and $h>0$, we estimate
\begin{IEEEeqnarray}{-l+}
c_{ab,h}=\underset{c\in\mathbb{C}}{\operatorname{arg\,min}}
\sum_{\nu :\,a,b\in\mathcal{I}_\nu }\sum_{f\in\mathcal{F}}
\left|P_{\nu h,ab}(f)-cR_{\nu ,ab}(f)\right|^2.
\label{eq:drift-pair-fit}
\end{IEEEeqnarray}
The coefficient $c_{ab,h}$ estimates the product $\delta_a(\tau_h)\delta_b(\tau_h)$ of the complex drift factors for VNA ports $a$ and $b$ at checkpoint $h$. To recover one drift factor per VNA port from these products using a simple linear fit, we use the complex logarithms of these products. Indeed, taking logarithmic magnitudes and unwrapping phases converts these products into sums. We write the complex logarithm of $c_{ab,h}$ as $\ln(|c_{ab,h}|)+\jmath\phi_{ab,h}$, where $\phi_{ab,h}$ is the phase of $c_{ab,h}$ unwrapped across the sequence of checkpoints; unwrapping removes jumps due to phase wrapping before we take phase differences in the fit. The prediction of $c_{ab,h}$ under the empirical drift model in~\eqref{eq:drift-monitoring} has the complex logarithm $\ln(\delta_a(\tau_h))+\ln(\delta_b(\tau_h))$. At each checkpoint $h>0$, $z_a$ is a candidate value for $\ln(\delta_a(\tau_h))$. We estimate the $N_{\mathrm A}$ values of $\ln(\delta_a(\tau_h))$ jointly across the pairs of VNA ports by solving the linear least-squares problem
\begin{equation}
\begin{split}
&\bigl\{\ln(\delta_a(\tau_h))\bigr\}_{a=1}^{N_{\mathrm A}}=\\
&\quad\underset{\mathbf{z}\in\mathbb{C}^{N_{\mathrm A}}}{\operatorname{arg\,min}}
\sum_{a<b}\left|z_a+z_b-\ln(|c_{ab,h}|)-\jmath\phi_{ab,h}\right|^2.
\end{split}
\label{eq:drift-gain-fit}
\end{equation}
We recover each drift factor $\delta_a(\tau_h)$ by exponentiating the corresponding entry $z_a$ of the minimizer of~\eqref{eq:drift-gain-fit}. The coefficient matrix of the pairwise linear fit must have full column rank to determine the individual gains. This holds for our four-port measurements; with two VNA ports, transmissions alone determine only the product $\delta_1\delta_2$. Then, separately at each frequency, we estimate the offsets from reflections by averaging over $\mathcal{P}_a\triangleq\{\nu :a\in\mathcal{I}_\nu \}$:
\begin{equation}
\beta_a(f,\tau_h)=\frac{1}{|\mathcal{P}_a|}
\sum_{\nu \in\mathcal{P}_a}
\left[P_{\nu h,aa}(f)-\delta_a^2(\tau_h)R_{\nu ,aa}(f)\right].
\label{eq:drift-offset-fit}
\end{equation}

For drift compensation, we interpolate $\ln(\delta_a)$ and $\beta_a$ linearly to main acquisition times $t_n$ between checkpoints. For the $n$th main acquisition, with observed port set $\mathcal{J}_n$, we correct the measured scattering matrix $\mathbf{S}_n^{\mathrm{meas}}(f)$ before estimating the DUT scattering matrix:
\begin{equation}
\mathbf{S}_n^{\mathrm{corr}}(f)=
\mathbf{D}_{\mathcal{J}_n}^{-1}(t_n)\bigl[\mathbf{S}_n^{\mathrm{meas}}(f)-\mathbf{B}_{\mathcal{J}_n}(f,t_n)\bigr]\mathbf{D}_{\mathcal{J}_n}^{-1}(t_n).
\label{eq:drift-correction}
\end{equation}
\subsection{Weighting of Measured Scattering Coefficients}
\label{subsec:weighting}

The errors in scattering coefficients measured at the VNA ports can have different variances, so we seek to adapt the weight we give each measured coefficient to its estimated error variance. Weighting by error variance is established in fitting models to complex frequency data~\cite{Schoukens1997NonparametricNoise,Ferranti2010VarianceWeightedVF} and in VNA calibration~\cite{Williams2003OptimalVNA}. We use repeated monitoring measurements to estimate relative weights for the nonlinear estimation of the DUT scattering matrix. Specifically, we use the mean squared magnitudes of monitoring prediction errors as proxies for their variances.

For each interior checkpoint $h$ and monitoring configuration $\nu$, we re-estimate $\delta_a$ and $\beta_a$ using (\ref{eq:drift-pair-fit})--(\ref{eq:drift-offset-fit}), where $a=1,\ldots,N_{\mathrm A}$ indexes the VNA ports. For these fits, we use only the initial checkpoint and the two checkpoints neighboring $h$ and exclude the measurements for configuration $\nu$.\footnote{For both prototypes, retaining all checkpoints except $h$ while still excluding the measurements for configuration $\nu$ from these fits left the unwrapped phases at these neighbors, the monitoring predictions, and the weights unchanged.} To predict the excluded monitoring measurement at checkpoint $h$, we linearly interpolate $\ln(\delta_a)$ and $\beta_a$ between the neighboring checkpoints to $\tau_h$. We denote by $\widehat{\mathbf P}_{\nu h}(f)$ the prediction obtained by substituting these interpolated parameters and the raw initial monitoring matrix $\mathbf R_\nu(f)$ into the right-hand side of (\ref{eq:drift-monitoring}). We define $e_{\nu h,ab}(f)\triangleq[\mathbf P_{\nu h}(f)-\widehat{\mathbf P}_{\nu h}(f)]_{ab}$ for the VNA port indices $a\leq b$ used in that measurement.\footnote{We exclude $a>b$ because reciprocity of all constituent parts makes the scattering matrix of the overall system symmetric.} The prediction $\widehat{\mathbf P}_{\nu h}(f)$ includes the estimated drift, so $e_{\nu h,ab}(f)$ quantifies the part of the monitoring measurement $\mathbf P_{\nu h}(f)$ not explained by our drift model in (\ref{eq:drift-monitoring}). For $m\in\{N_{\mathrm A}-1,N_{\mathrm A}\}$, we collect in $\mathcal H_m$ all pairs of a monitoring configuration $\nu$ and an interior checkpoint $h$ for which we use $m$ VNA ports to measure $\mathbf P_{\nu h}(f)$. We set $L_m\triangleq|\mathcal H_m|$ and average the squared magnitudes of the prediction errors over these monitoring records:
\begin{IEEEeqnarray}{-l+}
v_{m,ab}(f)\triangleq{}\frac{1}{L_m}\sum_{(\nu,h)\in\mathcal H_m}|e_{\nu h,ab}(f)|^2,\;1\leq a\leq b\leq m.
\label{eq:monitor_second_moment}
\end{IEEEeqnarray}
We next set $v_{\mathrm{ref}}(f)\triangleq\operatorname{median}_{1\leq a\leq b\leq N_{\mathrm A}}v_{N_{\mathrm A},ab}(f)$ and define the dimensionless residual weights
\begin{equation}
w_{m,ab}(f)\triangleq\operatorname*{clip}_{[0.01,10]}
\sqrt{\frac{v_{\mathrm{ref}}(f)}{\max(v_{m,ab}(f),0.01v_{\mathrm{ref}}(f))}},
\label{eq:monitor_weights}
\end{equation}
where the clipping operator limits each weight to the interval $[0.01,10]$. We estimate $v_{N_{\mathrm A},ab}(f)$ by averaging $|e_{\nu h,ab}(f)|^2$ only over monitoring records with $N_{\mathrm A}\times N_{\mathrm A}$ measured scattering matrices. Similarly, we estimate $v_{N_{\mathrm A}-1,ab}(f)$ by averaging $|e_{\nu h,ab}(f)|^2$ only over monitoring records with $(N_{\mathrm A}-1)\times(N_{\mathrm A}-1)$ measured scattering matrices. For $1\leq a\leq b\leq N_{\mathrm A}-1$, we retain separate values $v_{N_{\mathrm A},ab}(f)$ and $v_{N_{\mathrm A}-1,ab}(f)$. Both weight families use $v_{\mathrm{ref}}(f)$ for normalization and for the lower bound $0.01v_{\mathrm{ref}}(f)$ in the denominator.

We denote by $\nu_n$ the index of the TLN configuration used in the $n$th main acquisition, and by $m_n\triangleq|\mathcal J_n|=|\mathcal A_{\nu_n}|$ the number of VNA ports used in that acquisition. We further denote by $\mathcal T$ the set of indices of main acquisitions used to estimate the DUT scattering matrix. Using the MNT forward relation in (\ref{eq:forward_model}) and the drift-compensated measurements $\mathbf S_n^{\mathrm{corr}}(f)$ from (\ref{eq:drift-correction}), we define the fitting residual:
\begin{equation}
r_{n,ab}(\mathbf S;f)\triangleq[\boldsymbol{\Omega}_{\nu_n}(\mathbf S,\mathbf S_{\mathrm L,\nu_n}(f))-\mathbf S_n^{\mathrm{corr}}(f)]_{ab}.
\label{eq:weighted_fitting_residual}
\end{equation}
For the $n$th main acquisition, we multiply $r_{n,ab}(\mathbf S;f)$ by $w_{N_{\mathrm A},ab}(f)$ when $m_n=N_{\mathrm A}$, and by $w_{N_{\mathrm A}-1,ab}(f)$ when $m_n=N_{\mathrm A}-1$. We combine the weighted residuals from acquisitions using $N_{\mathrm A}-1$ or $N_{\mathrm A}$ VNA ports in one objective:
\begingroup\addtolength{\abovedisplayskip}{-3pt}
\begin{equation}
\mathcal L(\mathbf S;f)\triangleq\frac{1}{N_{\mathrm{obs}}}\sum_{\substack{n\in\mathcal T\\1\leq a\leq b\leq m_n}}\left|w_{m_n,ab}(f)\,r_{n,ab}(\mathbf S;f)\right|^2,
\label{eq:weighted_reconstruction}
\end{equation}
\endgroup
where $N_{\mathrm{obs}}\triangleq\sum_{n\in\mathcal T}m_n(m_n+1)/2$. We count each unique main TLN configuration and each upper-triangular coefficient once. We apply the same weight to the real and imaginary parts of each complex residual and obtain the weights solely from monitoring data. We also use these weights to select the row and column signs during initialization and to evaluate the validation loss, as detailed in Sec.~\ref{subsec:initialization}.

\subsection{Initialization and Refinement of the DUT Scattering Matrix Estimate}
\label{subsec:initialization}

In initial trials, we observed that starting nonlinear refinements from random initializations often yields poor estimates of the DUT scattering matrix for both considered prototypes. To reduce the risk that the nonlinear refinement converges to a poor local minimum, we thus obtain principled initializations based on the closed-form techniques developed in previous versions of the Virtual VNA~\cite{VirtualVNA1,VirtualVNA2,VirtualVNA3}. These initial estimates can be affected by measurement noise and systematic measurement errors. We therefore refine them by minimizing $\mathcal L(\mathbf S;f)$ using damped Gauss--Newton iterations, with validation measurements guiding stopping and selection of the final estimate. We detail initialization and refinement in turn below.

\emph{Closed-form initialization:} Using the scattering matrices measured at the calibrated VNA ports after the drift compensation of Sec.~\ref{subsec:drift}, we construct approximate and complete initial estimates by adapting the algebraic reconstructions in~\cite{VirtualVNA1,VirtualVNA3}. For the approximate estimate, we set the block describing scattering between NDA ports to zero. We combine the two individual load changes at each NDA port by linear least squares and enforce reciprocity. The complete estimate additionally uses paired load changes to recover scattering between NDA ports. We resolve the remaining row and column signs jointly using coupled-load measurements, following~\cite{VirtualVNA2}. For each sign combination, we multiply the residuals between the MNT predictions and these measurements by the weights of Sec.~\ref{subsec:weighting} and select the combination with the smallest sum of squared magnitudes of the weighted residuals. We enforce passivity by clipping the singular values at unity. We obtain five additional starts from the approximate estimate: two by scaling the blocks coupling accessible and NDA ports by 0.5 or 1.5, and three by adding symmetric complex Gaussian perturbations with Frobenius norm 0.02 times that of the estimate. We apply the same clipping to these variants, yielding seven starts.

\emph{Damped Gauss--Newton refinement:} We retain all structured configurations for training and set aside approximately 10\% of the random TLN configurations for validation, using the same split for the refinement of all seven initial estimates.\footnote{We use 3412 random configurations for training and 365 for validation for Prototype 1; for Prototype 2, we use 4498 for training and 502 for validation.} For each initialization, we first refine using structured training measurements and then all training measurements, using damped Gauss--Newton iterations~\cite[Sec.~10.3]{NocedalWright2006}. We choose this algorithm to exploit the least-squares form of $\mathcal L$ and the analytical Jacobian of the MNT predictions with respect to the independent DUT scattering coefficients. We derive this Jacobian in Appendix~\ref{app:fi_jacobian}. We optimize the independent upper-triangular entries of $\mathbf S$, enforcing reciprocity without imposing passivity. We initialize the damping parameter at $10^{-3}$ in each stage and adapt it during refinement. We first try the full Gauss--Newton step and halve it until the decrease in training loss is at least $10^{-4}$ times the decrease predicted from the gradient for that trial step. We impose no fixed iteration limit. Validation triggers early stopping after either ten consecutive accepted updates with validation loss more than 0.2\% above its best value, or fifty accepted updates without a relative validation improvement exceeding $10^{-5}$. Each stage returns the estimate with the lowest validation loss encountered during that stage. Validation measurements enter neither the algebraic reconstruction nor the refinement gradients. After refining all seven initializations {\color{black}separately} {\color{black}at} {\color{black}each} {\color{black}frequency,} we {\color{black}retain} the estimate {\color{black}of} {\color{black}the} {\color{black}DUT} {\color{black}scattering} {\color{black}matrix} with the lowest weighted validation mean squared error.

{\color{black}\emph{Additional initialization from neighboring frequencies:}} {\color{black}At} {\color{black}each} {\color{black}interior} {\color{black}frequency} {\color{black}point,} {\color{black}we} {\color{black}form} {\color{black}one} {\color{black}additional} {\color{black}initial} {\color{black}estimate} {\color{black}of} {\color{black}the} {\color{black}DUT} {\color{black}scattering} {\color{black}matrix} {\color{black}by} {\color{black}linearly} {\color{black}interpolating} {\color{black}the} {\color{black}magnitude} {\color{black}and} {\color{black}unwrapped} {\color{black}phase} {\color{black}of} {\color{black}each} {\color{black}scattering} {\color{black}coefficient} {\color{black}between} {\color{black}the} {\color{black}retained} {\color{black}estimates} {\color{black}at} {\color{black}the} {\color{black}immediately} {\color{black}lower} {\color{black}and} {\color{black}higher} {\color{black}frequency} {\color{black}points.} {\color{black}At the lowest [highest] measured frequency point, we instead linearly extrapolate these magnitudes and unwrapped phases from the retained estimates at the next [preceding] two frequency points.} {\color{black}We replace any negative extrapolated magnitude by zero and clip the singular values of this initial estimate at unity.} {\color{black}We} {\color{black}refine} {\color{black}this} {\color{black}estimate} {\color{black}directly} {\color{black}using} {\color{black}all} {\color{black}training} {\color{black}measurements} {\color{black}at} {\color{black}the} {\color{black}frequency} {\color{black}under} {\color{black}consideration,} {\color{black}with} {\color{black}the} {\color{black}same} {\color{black}damping,} {\color{black}stopping} {\color{black}rules,} {\color{black}and} {\color{black}validation} {\color{black}split} {\color{black}as} {\color{black}above.} {\color{black}We} {\color{black}select} {\color{black}the} {\color{black}final} {\color{black}estimate} {\color{black}$\widehat{\mathbf S}(f)$} {\color{black}by} {\color{black}the} {\color{black}lowest} {\color{black}weighted} {\color{black}validation} {\color{black}mean} {\color{black}squared} {\color{black}error} {\color{black}among} {\color{black}the} {\color{black}additional} {\color{black}refined} {\color{black}estimate} {\color{black}and} {\color{black}the} {\color{black}retained} {\color{black}estimate} {\color{black}from} {\color{black}the} {\color{black}original} {\color{black}seven} {\color{black}starts.}

{\color{black}\section{\texorpdfstring{PCB Design and\\Experimental Characterization}{PCB Design and Experimental Characterization}}
\label{sec:pcb}}

We first describe our TLN design in Sec.~\ref{subsec:hardware}. We then explain its characterization and examine the measured load responses in Sec.~\ref{subsec:pcb_characterization}.

\begin{figure*}[!t]
\centering
\includegraphics[scale=1.01912]{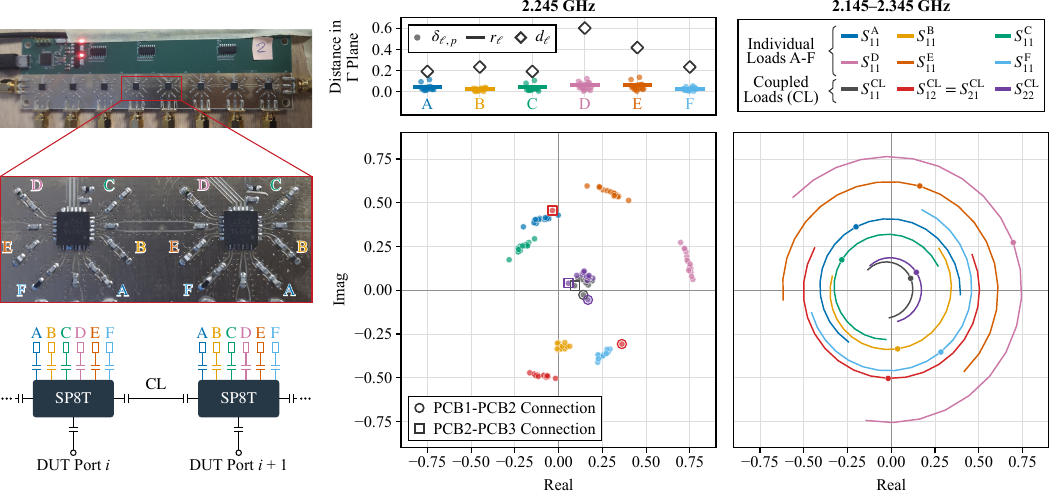}
\caption{PCB-realized TLN and its measured S-band scattering coefficients. Left: assembled PCB, enlargement of the highlighted PCB portion corresponding to two ``virtual'' VNA ports, and corresponding schematic. Each switch can route its ``virtual'' VNA port to one of six individual loads (A--F) or a neighboring switch. A connection between two neighboring switches constitutes a CL. Center: dispersion of measured responses at 2.245~GHz across the 16 utilized ``virtual'' VNA ports. An RG178 coaxial cable (305~mm) is attached to each PCB port; the characterization plane is at the cable's free end, so the displayed TLN characteristics include the cables. CL responses differ between port pairs on the same PCB and on separate PCBs; circles and squares identify the mutually distinct PCB1--PCB2 and PCB2--PCB3 CLs, respectively. The top panel compares variation across ``virtual'' VNA ports for each individual load (dots: distances $\delta_{\ell,p}$ from the mean reflection coefficient; bars: root mean square (RMS) $r_\ell$ of these distances) with separation $d_\ell$ from the nearest other individual load's mean (diamonds). Right: dispersion of representative measured responses across the considered frequency points between 2.145 and 2.345~GHz; dots mark 2.245~GHz.}
\label{fig:pcb}
\end{figure*}

\subsection{TLN Design}
\label{subsec:hardware}

We implement the TLN using the modular PCB architecture of~\cite{VirtualVNAAWPL}, but replace its SKY13414-485LF switches with HMC321ALP4E single-pole eight-throw (SP8T) switches.\footnote{Our PCBs have two copper layers and use Rogers 4003 laminate.} Compared with the PCB in~\cite{VirtualVNAAWPL}, our present design thus provides six individual loads per ``virtual'' VNA port instead of three.\footnote{Six individual loads are \emph{not} essential for the Virtual VNA concept: for $N_{\mathrm S}>1$, two distinct individual loads can suffice when coupled loads provide additional distinct effective terminations~\cite{WirelessMultiportSensing}. We chose six here with future use of the same PCB in multiple frequency bands in mind. The detailed design rationale for the PCB and operation across multiple frequency bands are outside the scope of the present work.} Each PCB has eight ports, one per switch, with subminiature version A (SMA) connectors; these ports can serve as ``virtual'' VNA ports when connected to NDA DUT ports via coaxial cables. Two additional SMA connectors are connected to the first and last switches of each PCB and allow us to join successive PCBs or connect the first switch on the first PCB to the last VNA port. Each switch has eight settings: six terminate the connected DUT port with one of six individual loads labeled A--F in the left part of Fig.~\ref{fig:pcb}, and the other two connect that DUT port to a neighboring switch or, for the first and last switches on each PCB, to the corresponding additional SMA connector. A coupled load is formed when two neighboring switches are both configured to connect their DUT ports to each other. We block direct currents with nine 100~pF series capacitors per switch. For loads A--F, we connect each of the six corresponding switch output ports via a blocking capacitor to a lumped component connected to ground: nominal 4~pF and 2~pF capacitors for A and C, respectively, and nominal 1~\textmu{}H, 3~nH, 1~nH, and 96~nH inductors for B, D, E, and F, respectively. The traces from the blocking capacitors to the lumped components are about 1.2--1.6~mm long.

The Virtual VNA concept does not require specific loads, such as ideal calibration standards; instead, it can operate with arbitrary individual loads as long as their reflection coefficients are known and mutually distinct~\cite{VirtualVNA2,VirtualVNAAWPL}. Nonetheless, sets of individual loads whose reflection coefficients are as mutually distinct as possible at the operating frequency are preferable. Indeed, we expect larger separations between the individual loads' reflection coefficients to produce larger changes in the measured scattering coefficients when switching loads, making these changes easier to distinguish from measurement noise. However, we cannot generally specify which set of individual loads gives the most accurate estimate of the DUT's scattering matrix without exact knowledge of that matrix, the DUT--V2NA connection pattern, and the measurement noise statistics.

We refer to a TLN port connected to an NDA DUT port as a ``virtual'' VNA port because VNA measurements at the accessible DUT ports for different TLN configurations let us estimate scattering coefficients of the DUT involving that NDA port~\cite{VirtualVNA2,VirtualVNAAWPL}. We use 13 switches on two PCBs for Prototype~1 (i.e., 12 ``virtual'' ports) and 17 switches on three PCBs for Prototype~2 (i.e., 16 ``virtual'' ports). We connect DUT port $p_0$ to the SMA connector for DUT cables at the first switch on the first PCB. This switch routes $p_0$ either to the last VNA port or, through a coupled load, to the NDA port connected to the second switch. Three switches on the second PCB remain unused for Prototype~1, and seven switches on the third PCB remain unused for Prototype~2.

To program our TLN, we send a three-byte command containing the eight three-bit switch settings from Python to each PCB's microcontroller via a universal serial bus (USB) serial interface. The microcontroller loads three eight-bit shift registers, whose outputs provide the three control bits required by each switch.

\subsection{TLN Characterization}
\label{subsec:pcb_characterization}

Before the main acquisition, we use a two-port VNA to measure the reflection coefficients of all six individual loads at each used switch and the full $2\times2$ scattering matrix of each coupled load between two neighboring used switches. We perform these measurements at 21 equally spaced frequencies in the S band from 2.145 to 2.345~GHz, centered at 2.245~GHz. We define the reference planes of the ``virtual'' VNA ports to be at the free ends of the RG178 cables of length 305~mm used to connect the PCBs to the DUT, such that those cables are included in the TLN characterization. We assume that an individual load's reflection coefficient does not depend on the settings of other switches, and that a coupled load's scattering matrix does not depend on the settings of switches outside the connected pair. For DUT reconstruction, we therefore form $\mathbf S_{\mathrm L,\nu}$ for configuration $\nu$ from the measured reflection coefficients of the selected individual loads and the measured scattering matrices of the selected coupled loads.

The center column of Fig.~\ref{fig:pcb} shows the reflection coefficients of all six individual load types at the 16 ``virtual'' ports used for Prototype~2 at 2.245~GHz. For load type $\ell\in\{\mathrm A,\ldots,\mathrm F\}$, $\delta_{\ell,p}$ is the modulus of the difference between the reflection coefficient of load $\ell$ at virtual port $p$ and the arithmetic mean of the 16 complex reflection coefficients for load type $\ell$. We define $r_\ell$ as the root mean square (RMS) of these 16 distances and $d_\ell$ as the distance from that mean to the closest mean among the other five load types. Across the six load types, $r_\ell$ ranges from about 0.02 to 0.06, and $d_\ell$ from about 0.19 to 0.60. We obtain $r_\ell<d_\ell$ for all six load types. These means serve only the figure's statistics. The right panel shows the frequency dependence of the reflection coefficients of loads A--F at PCB2 switch~4 and the scattering coefficients of the coupled load between PCB2 switches~4--5. Across the considered frequency band, the unwrapped phases of the reflection coefficients of loads A--F vary by up to 237.46\textdegree{}, while their magnitudes vary by less than 0.05.\footnote{This large phase variation is expected because the reference planes are defined such that the 305~mm coaxial cables form part of the characterized loads.}

\section{Experimental Validation}
\label{sec:experiments}

In this section, we first present the two antenna arrays constituting our DUTs as well as our measurement setup and protocol in Sec.~\ref{subsec:protocol}. We define the performance metrics in Sec.~\ref{subsec:metrics}. We then compare the estimated and conventionally measured DUT scattering matrices, as well as the TARC values calculated from {\color{black}them,} {\color{black}and} {\color{black}examine} {\color{black}their} {\color{black}accuracy} {\color{black}across} {\color{black}the} {\color{black}measured} {\color{black}frequency} {\color{black}band} in Sec.~\ref{subsec:results}. Next, we assess the effects of the DUT--V2NA connection pattern, drift compensation, measurement weighting, and initialization in Sec.~\ref{subsec:ablations}. Finally, we examine how the number of acquired random TLN configurations and synthetically added measurement noise affect the accuracy of the estimated scattering matrices and TARC values in Sec.~\ref{subsec:budget}.

\subsection{Experimental Setup and Procedure}
\label{subsec:protocol}

\begin{figure}[!ht]
\centering
\includegraphics[scale=1.00006]{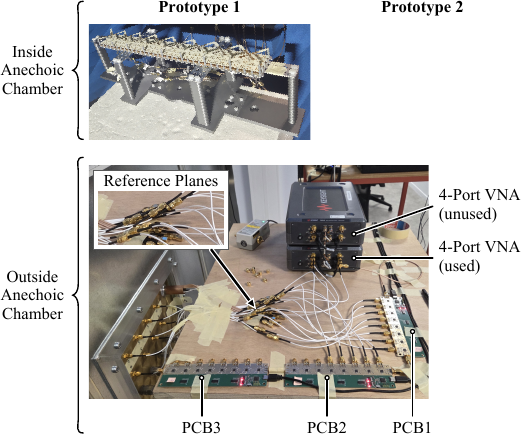}
\caption{Photographs of the experimental setup. The DUT is inside the anechoic chamber; the Virtual VNA hardware is outside. The indicated cable junctions define the reference planes. The Virtual VNA uses one four-port VNA and up to three PCBs interconnected via SMA connectors, each providing eight ``virtual'' VNA ports. The second four-port VNA is used only to form an eight-port VNA for ground-truth measurements, as described in \hyperref[app:ground-truth]{Appendix~\ref*{app:ground-truth}}.}
\label{fig:experimental-setup}
\end{figure}

\emph{DUTs:} We validate the proposed Virtual VNA~4.0 considering two antenna arrays as DUTs. These multiband antenna arrays with shared apertures were designed in prior work for satellite ground-station reception with electronic beam steering. Prototype~1 (proposed and characterized in~\cite{Rasanen2026Prototype1}) has 16 S-band ports; we maintain its 256 X-band ports terminated with 50~{\fontencoding{U}\fontfamily{psy}\selectfont\symbol{87}} matched loads throughout this work. Prototype~2 (proposed and characterized in~\cite{RasanenPrototype2TBD}) has 20 S-band ports; we maintain its 20 C-band ports terminated with 50~{\fontencoding{U}\fontfamily{psy}\selectfont\symbol{87}} matched loads and its 160 X-band ports terminated with open circuits throughout this work. For both prototypes, we characterize only the S-band ports and leave multiband characterization for future work.

\begin{figure*}[!t]
\centering
\includegraphics[scale=1.01399]{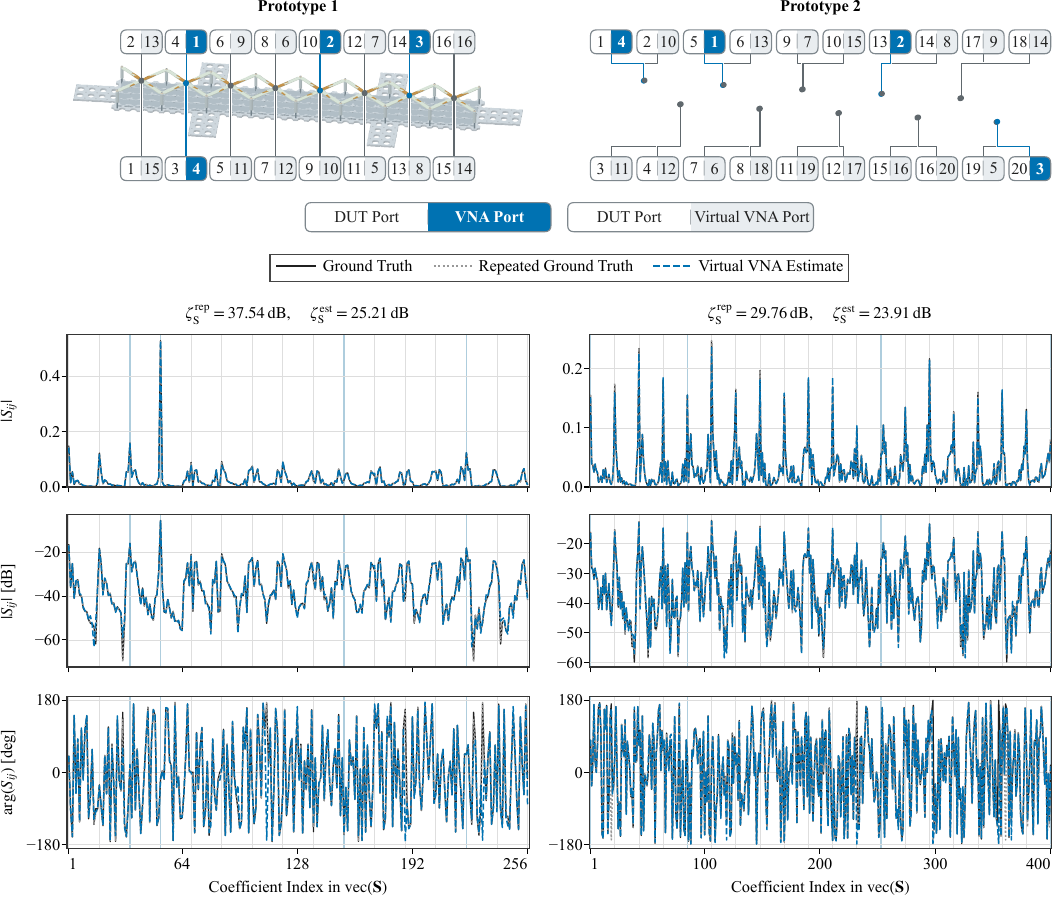}
\caption{Comparison of virtual VNA estimates and directly measured scattering matrices for both considered prototypes at 2.245~GHz, using $N_{\mathrm{A}}=4$. Top: Fisher-optimized DUT-to-VNA connection patterns. Labels list the DUT port number on the left (white background) and the connected V2NA port number on the right. Blue and light-gray backgrounds on the right identify physical and ``virtual'' VNA ports, respectively. The three plot rows show magnitude, magnitude in dB, and wrapped phase of the column-vectorized scattering matrix. Two independently conducted ground-truth measurements [solid black and dotted gray] and the Virtual VNA estimate [dashed blue] are shown. Exact agreement between the ground-truth measurements represents ideal measurement repeatability{\color{black}.} {\color{black}When evaluating $\zeta_{\mathrm{S}}^{\mathrm{rep}}$ and $\zeta_{\mathrm{S}}^{\mathrm{est}}$, we compare the first conventional pass and the Virtual VNA estimate, respectively, with the second conventional pass.} Thin gray vertical lines identify reflection coefficients, with blue lines identifying directly observed ones.}
\label{fig:s-reconstruction}
\end{figure*}

\begin{figure}[!t]
\centering
\includegraphics[scale=1.0]{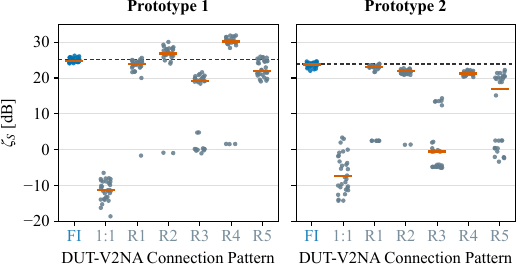}
\caption{{\color{black}{\color{black}Scattering-matrix estimation accuracy $\zeta_{\mathrm S}$ at} 2.245~GHz for seven DUT--V2NA connection patterns. We generate synthetic VNA observations from measured DUT and TLN characteristics and prescribe the same SNR for every pattern within each prototype: 59.27~dB for Prototype~1 and 51.85~dB for Prototype~2. Each marker represents one of 30 noise realizations. Orange bars mark medians; {\color{black}dashed lines show the experimental result with the FI pattern from Fig.~\ref{fig:s-reconstruction}.}}}
\label{fig:fi-connection-comparison}
\end{figure}

\emph{Experimental setup:} We place each DUT in turn in an anechoic chamber and keep the four-port Keysight P5024B VNA and the TLN outside, as shown in Fig.~\ref{fig:experimental-setup}. Three accessible DUT ports connect directly to the VNA, and the fourth connects through the TLN to the VNA. We define the calibrated reference planes at the indicated cable junctions; the fixed cables from these junctions to the antennas are treated as part of the DUT. Section~\ref{subsec:pcb_characterization} describes the TLN characterization at these interfaces. The three-dimensional renderings of both prototypes, the DUT port numbering, and the selected connections between each DUT, the VNA, and the TLN are displayed in Fig.~\ref{fig:s-reconstruction}. We number the four physical VNA ports 1--4 and the additional ``virtual'' VNA ports 5--16 for Prototype~1 and 5--20 for Prototype~2.

\emph{FI-based design of the DUT--V2NA connection pattern:} We obtain the nominal DUT scattering matrices from the full-wave simulations conducted for the work presented in~\cite{Rasanen2026Prototype1,RasanenPrototype2TBD}. The simulations use the same terminations of the non-S-band DUT ports as in our experiments, but omit the coaxial cables that we consider part of the DUTs in our experiments. We do not expect these cables to significantly change which pairs of DUT ports couple strongly or weakly. We use measured TLN characteristics for the DUT--V2NA connection pattern design, but we remeasure the TLN characteristics used for DUT estimation just before the main measurements. We apply our FI-based design of the DUT--V2NA connection pattern at 2.245~GHz, assuming an SNR of 30~dB. For the ensemble objective $\mathit{\Psi}$ in Sec.~\ref{subsec:fisher_design}, we use the nominal DUT scattering matrix and eight perturbed versions thereof. Before passivity rescaling, the added perturbations have Frobenius norms of $(2,5,10,2,5,10,2,5)\%$ of $\lVert\mathbf S_0\rVert_{\mathrm F}$. We cap each perturbed scattering matrix's largest singular value at 0.999 {\color{black}and} weight the mean and lowest scores by $\alpha=0.75$ and $1-\alpha=0.25$, {\color{black}respectively.}

We rank 1000 candidate DUT--V2NA connection patterns using only the nominal DUT scattering matrix, without its perturbed versions. Starting from the candidate with the highest nominal score, we perform four independent searches using the ensemble objective $\mathit{\Psi}$ evaluated on the nominal matrix and all eight perturbed versions. Each search tests 96 random exchanges of the V2NA port assignments of two DUT ports. We accept an exchange if it increases $\mathit{\Psi}$ by more than $10^{-9}$. Search and final selection use separate fixed sequences of random TLN configurations, generated as described in the measurement protocol below.

\emph{Measurement protocol:} We conduct our measurements at 21 equally spaced frequencies from 2.145 to 2.345~GHz, with a VNA source-power setting of 13~dBm and an intermediate frequency bandwidth of 500~Hz. We report the main performance metrics at 2.245~GHz {\color{black}and} {\color{black}assess} {\color{black}estimation} {\color{black}accuracy} {\color{black}across} {\color{black}all} {\color{black}21} {\color{black}frequencies.} For each DUT, we begin with two independent conventional reference measurements of its full scattering matrix, each following the conventional approach illustrated in Fig.~\ref{fig:principle-comparison}(a) and the procedure described in Appendix~\ref{app:ground-truth}; our repetition of the reference measurement under nominally identical conditions allows us to assess its variability, since it has finite accuracy. We then characterize the TLN, as described in Sec.~\ref{subsec:pcb_characterization}, before acquiring the main measurements.

For the reference measurements, we use a single eight-port VNA formed by cascading two four-port VNAs. We calibrate the eight-port VNA separately before each pass. The second pass provides the reference against which we evaluate the Virtual VNA estimate. We compare the first pass with this reference to assess the repeatability of the conventional measurement. Each reference pass took roughly 20~min with our experimental settings. After the TLN characterization, we calibrate the four-port VNA and use it to acquire the main measurements of the connected DUT and TLN for different TLN configurations, keeping the physical DUT--V2NA connection pattern fixed. The raw measured data contain 103 structured and 3777 random main acquisitions for Prototype~1, and 169 structured and 5000 random main acquisitions for Prototype~2.

For the structured configurations used in our closed-form initialization, we select three individual loads separately at each NDA port from their measured reflection coefficients at 2.245~GHz. We choose the three loads to maximize the minimum pairwise separation of their reflection coefficients in the complex plane, breaking ties by triangle area. The selected loads are A, B, and D, except at ``virtual'' VNA ports~10, 14, and 15 for Prototype~1 and ports~10, 14, 15, and 18 for Prototype~2, where we use A, D, and F. We use the V2NA port numbering shown in Fig.~\ref{fig:s-reconstruction}. We use D as the reference load at every NDA port and order the two alternatives by decreasing distance from the reference load. In the reference TLN configuration, every NDA port is terminated by its reference load. Following~\cite{VirtualVNA2}, the structured sequence of TLN configurations contains one reference configuration, one change to each alternative at each NDA port, one simultaneous change to the first alternatives for each pair of NDA ports, and one configuration for each available coupled load. All other NDA ports remain terminated by their reference loads. To construct the sequence of random TLN configurations, we select loads at successive ports of the TLN, starting at the accessible--NDA boundary. At each available adjacent pair, we select a coupled load with probability 0.125; coupled pairs do not overlap. When we do not couple $p_0$ to the neighboring NDA port, we keep $p_0$ connected through the TLN to physical VNA port 4. At each uncoupled NDA port, we choose uniformly among all six individual loads. All random configurations are distinct from each other and from the structured configurations.

For drift monitoring and compensation, we measure ten fixed monitoring configurations initially, after 10, 25, and 50 main acquisitions, and then after every 50 further main acquisitions. We choose this schedule because drift causes the responses measured for fixed TLN configurations to decorrelate more rapidly at the beginning of the acquisition. These repeats give 800 and 1070 additional monitoring acquisitions, respectively, which we use for drift compensation and estimation of relative weights for the residuals of the measured scattering coefficients, as described in Secs.~\ref{subsec:drift} and~\ref{subsec:weighting}, respectively, rather than as DUT fitting observations.

With our experimental settings, we acquire the main and monitoring measurements in about 104 and 144~min for Prototypes~1 and~2, respectively. We did not extensively optimize the acquisition speed, and we acquired large sets of random TLN configurations to support the ablation studies in Fig.~\ref{fig:measurement-budget}; the large numbers of measured random TLN configurations should thus not be mistaken as representing minimum requirements of the Virtual VNA method. Importantly, the main measurement sequence requires no manual intervention. In contrast, using the same four-port VNA for the conventional approach in Fig.~\ref{fig:principle-comparison}(a) would require at least 19 and 34 manual changes of the DUT--VNA connection pattern~\cite{GordonStinsonCoverings} (involving at least 38 and 62 cable reconnections) for Prototypes~1 and~2, respectively. Even with the eight-port VNA used for our reference measurements, our acquisition sequences still require 5 and 8 pattern changes and 20 and 32 cable reconnections per pass, respectively, as detailed in Appendix~\ref{app:ground-truth}.

\begingroup
\subsection{Performance Metrics}
\label{subsec:metrics}

\emph{Scattering Matrix:} We use the $\zeta$ metric of earlier Virtual VNA studies~\cite{VirtualVNA2,VirtualVNAAWPL,VirtualVNA3,VirtualVNA31}, defined as a ratio of standard deviations:
\begin{equation}
\zeta_{\mathrm S}\triangleq\frac{\operatorname{SD}(\mathbf S^{\mathrm{ref}})}{\operatorname{SD}(\mathbf S^{\mathrm{cmp}}-\mathbf S^{\mathrm{ref}})},
\label{eq:scattering_quality}
\end{equation}
where $\mathbf S^{\mathrm{ref}}$ is the DUT scattering matrix obtained from the second conventional reference measurement. For $\mathbf S^{\mathrm{cmp}}$, we use either the DUT scattering matrix from the first conventional reference measurement or the Virtual VNA estimate, obtaining $\zeta_{\mathrm S}^{\mathrm{rep}}$ or $\zeta_{\mathrm S}^{\mathrm{est}}$, respectively. Larger $\zeta_{\mathrm S}$ values indicate closer agreement between $\mathbf S^{\mathrm{cmp}}$ and $\mathbf S^{\mathrm{ref}}$.
\par\endgroup

\emph{TARC:} The TARC is a key performance indicator for antenna engineers, quantifying collective port matching under a prescribed coherent excitation~\cite{Manteghi2005MultiportTARC,FritzAndrade2020CorrectTARC}. Here, we assess how accurately the TARC can be evaluated from the scattering matrix estimated by the virtual VNA. For a nonzero incident power-wave vector $\mathbf{a}_q\in\mathbb{C}^{N}$ at the DUT's reference planes, the TARC is defined as the square root of the ratio of total outgoing to incident power at the DUT ports:
\begin{equation}
\varGamma_{\mathrm{TARC}}(\mathbf{S},\mathbf{a}_q)
\triangleq\frac{\lVert\mathbf{S}\mathbf{a}_q\rVert_2}
       {\lVert\mathbf{a}_q\rVert_2}.
\label{eq:tarc}
\end{equation}
We use the same two beamforming-oriented excitation choices for both prototypes: (i)~for array-factor (AF) excitation, we use unit-magnitude excitation coefficients with steering phases determined by the element positions, including fixed phase offsets associated with port orientation~\cite[Ch.~6]{Balanis2016AntennaTheory}; (ii)~for complex-conjugate (CC) excitation, we use excitation coefficients $\mathbf{a}_q^{\mathrm{CC}}\propto\mathbf{f}_q^*$, where $\mathbf{f}_q$ contains the complex embedded-element field responses for the prescribed direction and polarization. CC excitation maximizes the realized gain for that direction and polarization at fixed total incident power~\cite[(7)]{Hessel1971RealizedGainArrays}; unlike the AF coefficients, the CC coefficients vary in both amplitude and phase. For each prototype and each excitation choice, we consider 181 prescribed excitation vectors $\mathbf{a}_q$, $q=1,\ldots,181$, each specifying the complex amplitudes of the incident waves at all $N$ DUT ports. The excitation index increases with the steering angle from \textminus{}90\textdegree{} to 90\textdegree{} in 1\textdegree{} steps in the plane with the azimuth angle fixed at 0\textdegree{}, using the coordinate conventions of~\cite{Rasanen2026Prototype1,RasanenPrototype2TBD}. {\color{black}We} {\color{black}retain} {\color{black}this} {\color{black}full} {\color{black}angular} {\color{black}sweep} {\color{black}for} {\color{black}TARC} {\color{black}evaluation,} {\color{black}although} {\color{black}Prototype~1} {\color{black}has} {\color{black}a} {\color{black}target} {\color{black}steering} {\color{black}range} {\color{black}of} {\color{black}\textpm{}50\textdegree{}~\cite{Rasanen2026Prototype1}.} For CC excitation, we use the component along the polar-angle unit vector of the measured embedded-element fields, with reference planes at the antenna SMA ports. {\color{black}For} {\color{black}the} {\color{black}comparison} {\color{black}across} {\color{black}frequency,} {\color{black}we keep both sets of 181 excitation vectors} {\color{black}fixed} {\color{black}at} {\color{black}their} {\color{black}2.245~GHz} {\color{black}values.}

\subsection{Scattering-Matrix Reconstruction and TARC Prediction}
\label{subsec:results}

\begingroup
Upon visual inspection, the Virtual VNA estimate and both conventional measurements almost coincide over most scattering coefficients in Fig.~\ref{fig:s-reconstruction}, in both magnitude and phase. Local differences are most apparent for coefficients with very small magnitudes. At 2.245~GHz, we obtain $\zeta_{\mathrm S}^{\mathrm{est}}=25.21$ and 23.91~dB for Prototypes~1 and~2, respectively. For Prototype~1, DUT port~4 is damaged, which results in a clear discrepancy between the measured DUT scattering matrix and the nominal simulated DUT scattering matrix used for the FI-based design of the DUT--V2NA connection pattern.\footnote{At 2.245~GHz, the second conventional measurement pass gives a return loss of 5.54~dB at port~4, more than 10~dB lower than at any other DUT port. In the simulated DUT scattering matrix, the return loss is 20.52~dB at port~4 and similar at the other ports.} We nevertheless achieve good reconstruction accuracy, presumably because the simulated DUT scattering matrix still contains useful information about which pairs of DUT ports are coupled strongly or weakly. The independent conventional passes agree more closely with each other than the Virtual VNA estimate agrees with the second conventional pass, with $\zeta_{\mathrm S}^{\mathrm{rep}}=37.54$ and 29.76~dB. These higher but finite values put the reconstruction accuracy in context: even repeating the conventional measurement does not produce identical scattering matrices.
\par\endgroup

\begin{figure}[!t]
\centering
\includegraphics[scale=1.00006]{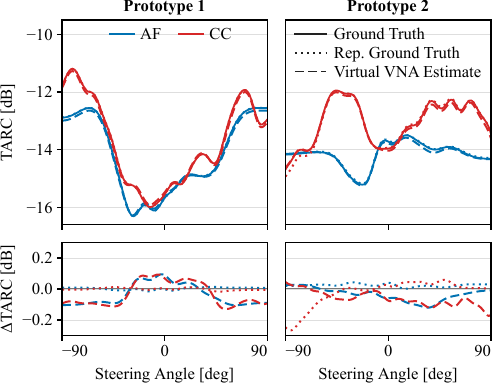}
\caption{Comparison of the TARC computed from the virtual VNA estimates and directly measured scattering matrices for the two considered prototypes at 2.245~GHz. Lower panels show differences from ground truth in dB; the steering angle increases from \textminus{}90\textdegree{} to 90\textdegree{} in 1\textdegree{} steps in the plane with the azimuth angle fixed at 0\textdegree{}.}
\label{fig:tarc}
\end{figure}

\begingroup
Based on the Virtual VNA estimate of each DUT's scattering matrix, we closely reproduce the TARC curves for both excitation choices across all 181 prescribed excitation vectors in Fig.~\ref{fig:tarc}. For Prototype~1, the RMS errors are 0.08~dB for both AF and CC excitations. For Prototype~2, they are 0.05~dB and 0.08~dB, respectively. All four RMS errors are below 0.1~dB; the maximum absolute errors across both excitation choices are 0.13~dB for Prototype~1 and 0.17~dB for Prototype~2.

The required precision of the TARC estimate for a matching assessment depends on the margin to the specified TARC limit. The paper presenting the design of Prototype~1 uses a TARC below \textminus{}6~dB as a criterion for acceptable matching~\cite{Rasanen2026Prototype1}. In Fig.~\ref{fig:tarc}, all TARC values calculated from $\mathbf S^{\mathrm{ref}}$ are below \textminus{}11~dB for both prototypes and both excitation choices. The TARC errors are therefore small compared with the margin to the \textminus{}6~dB limit. The Virtual VNA~4.0 therefore reproduces the conventional assessment of acceptable matching for both arrays.
\par\endgroup

\begin{figure}[!t]
\centering
\includegraphics[scale=1.0]{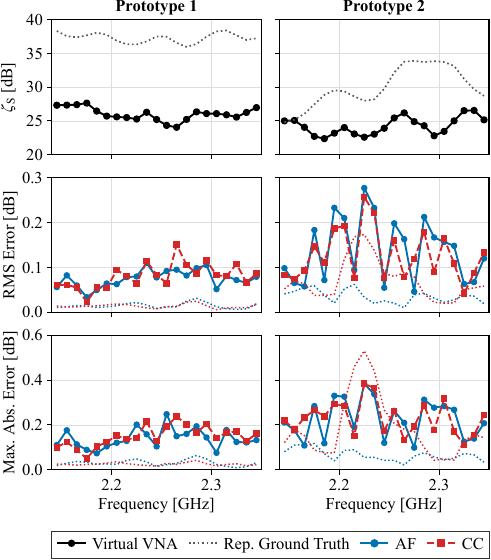}
\caption{{\color{black}{\color{black}Accuracy across the considered S-band frequency points for the two prototypes:} {\color{black}$\zeta_{\mathrm S}$ (top), RMS TARC error (middle), and maximum absolute TARC error (bottom).} All comparisons use the second conventional pass as reference.}}
\label{fig:frequency-performance}
\end{figure}

\begingroup
{\color{black}\emph{Accuracy across frequency:}} {\color{black}We use the same DUT--V2NA connection pattern (optimized based on FI for the central frequency point at 2.245~GHz) and TLN configurations throughout the measured band.} {\color{black}Across the 21 frequency points,} {\color{black}$\zeta_{\mathrm S}^{\mathrm{est}}$} {\color{black}ranges} {\color{black}from} {\color{black}24.05} {\color{black}to} {\color{black}27.64~dB} {\color{black}for} {\color{black}Prototype~1} {\color{black}and} {\color{black}from} {\color{black}22.37} {\color{black}to} {\color{black}26.55~dB} {\color{black}for Prototype~2, as displayed in Fig.~\ref{fig:frequency-performance}.} {\color{black}For} {\color{black}the} {\color{black}Virtual} {\color{black}VNA} {\color{black}estimates,} {\color{black}the} {\color{black}largest} {\color{black}TARC} {\color{black}RMS} {\color{black}errors} {\color{black}across} {\color{black}frequency} {\color{black}and} {\color{black}both} {\color{black}excitation} {\color{black}choices} {\color{black}are} {\color{black}0.15} {\color{black}and} {\color{black}0.28~dB}{\color{black},} {\color{black}and} {\color{black}the} {\color{black}largest} {\color{black}absolute} {\color{black}errors} {\color{black}are} {\color{black}0.25} {\color{black}and} {\color{black}0.38~dB}{\color{black},} {\color{black}respectively.} {\color{black}For Prototype~2, {\color{black}some TARC errors are notably smaller} for the Virtual VNA than for the repeated conventional {\color{black}measurement; of course, both quantify agreement} with the second conventional pass, {\color{black}which has itself a finite measurement accuracy.}}
\par\endgroup

\par\medskip\noindent\begin{minipage}[b]{\columnwidth}\setlength{\parindent}{1em}
\subsection{Methodological Ablations}
\label{subsec:ablations}

\begingroup
The Virtual VNA~4.0 combines four methodological advances, as summarized in Sec.~\ref{sec:introduction} and detailed in Sec.~\ref{sec:methodology}. We assess their {\color{black}effects} {\color{black}through} {\color{black}comparisons} {\color{black}of} {\color{black}connection} {\color{black}patterns} {\color{black}and} by disabling or replacing {\color{black}individual} {\color{black}processing} {\color{black}steps.} Since DUT--V2NA connection design precedes the main acquisition, we study it numerically using measured DUT and TLN characteristics. We assess the three advances in postprocessing by reprocessing the measured acquisitions.
\par\endgroup
\end{minipage}\par

\begingroup
\emph{FI-based DUT--V2NA connection design:} We use the measured DUT scattering matrix $\mathbf S^{\mathrm{ref}}$ and the measured TLN characteristics to synthesize VNA measurements, to which we add independent circular complex Gaussian noise. For each prototype, we compare seven connection patterns: the FI-optimized pattern, the identity pattern (1:1) illustrated in Fig.~\ref{fig:principle-comparison}(b),\footnote{In the identity pattern, the $i$th DUT port is connected to the $i$th V2NA port for every $i=1,\ldots,N$, including both physical and ``virtual'' VNA ports.} and five random patterns (R1--R5). We use 30 {\color{black}noise} realizations and the same estimation {\color{black}procedure} {\color{black}for} {\color{black}every} {\color{black}pattern.} This comparison evaluates the complete reconstruction algorithm, so it is not known a priori whether the pattern selected by our FI criterion will yield the most accurate estimates. {\color{black}We} {\color{black}retain} {\color{black}the} noise {\color{black}variance} {\color{black}chosen} {\color{black}for} the {\color{black}FI} {\color{black}pattern} {\color{black}by} {\color{black}matching} {\color{black}its} median $\zeta_{\mathrm S}$ over {\color{black}five noise realizations} {\color{black}to} within 1~dB of the experimental {\color{black}value.} We {\color{black}prescribe} {\color{black}the} {\color{black}same} {\color{black}SNR} {\color{black}for} {\color{black}every} {\color{black}pattern:} {\color{black}59.27~dB} {\color{black}for} {\color{black}Prototype~1} {\color{black}and} {\color{black}51.85~dB} {\color{black}for} {\color{black}Prototype~2,} {\color{black}using} {\color{black}the} {\color{black}definition} {\color{black}of} {\color{black}SNR} {\color{black}in} {\color{black}Sec.~}{\color{black}\ref{subsec:fisher_design}}{\color{black}.}

{\color{black}For} {\color{black}both} {\color{black}prototypes,} {\color{black}the} {\color{black}FI} {\color{black}pattern} {\color{black}has} {\color{black}the} {\color{black}highest} {\color{black}minimum} {\color{black}$\zeta_{\mathrm S}$} {\color{black}among} {\color{black}the} seven {\color{black}tested} patterns {\color{black}over the 30 noise realizations:} {\color{black}24.07~dB} for Prototype~1 {\color{black}and} {\color{black}22.01~dB} {\color{black}for} {\color{black}Prototype~2.} {\color{black}For Prototype~1, two random patterns (R2 and R4) have higher $\zeta_{\mathrm S}$ medians,} {\color{black}but} {\color{black}their} {\color{black}lowest} {\color{black}$\zeta_{\mathrm S}$} {\color{black}values} {\color{black}fall} {\color{black}below} {\color{black}2~dB}{\color{black},} {\color{black}making} {\color{black}these} {\color{black}patterns} {\color{black}less} {\color{black}suitable} in {\color{black}practice,} {\color{black}where} accurate {\color{black}estimation} {\color{black}is} {\color{black}required} across noise realizations. {\color{black}For Prototype~2, FI has not only the highest minimum $\zeta_{\mathrm S}$ but also the highest median $\zeta_{\mathrm S}$.} {\color{black}The} {\color{black}identity} {\color{black}pattern} {\color{black}(1:1)} {\color{black}performs} {\color{black}poorly} {\color{black}for} {\color{black}both} {\color{black}prototypes,} {\color{black}possibly} {\color{black}because} {\color{black}it} {\color{black}connects} {\color{black}all} {\color{black}four} {\color{black}physical} {\color{black}VNA} {\color{black}ports} {\color{black}to} {\color{black}DUT} {\color{black}ports~1--4,} {\color{black}which} {\color{black}are} {\color{black}clustered} {\color{black}at} {\color{black}one} {\color{black}end} {\color{black}of} {\color{black}each} {\color{black}array,} {\color{black}as} {\color{black}seen} in {\color{black}Fig.~}{\color{black}\ref{fig:s-reconstruction}}{\color{black}.}
\par\endgroup

\begin{table}[!t]
\centering
\caption{Effect of disabling one of the three advances in postprocessing on the Virtual VNA's accuracy at \textup{2.245~GHz}. For each prototype, the FI-optimized connection pattern is used throughout.}
\label{tab:processing_ablations}
\includegraphics[scale=1.0]{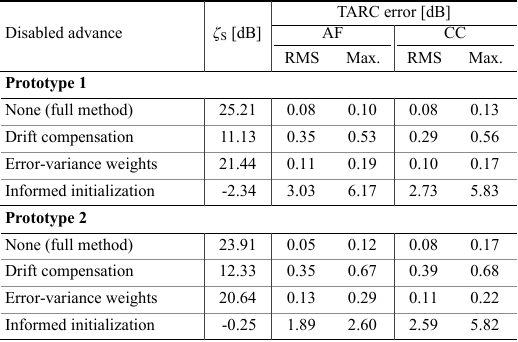}
\end{table}

\begingroup
\emph{Drift compensation:} Disabling drift compensation reduces $\zeta_{\mathrm S}$ to 11.13~dB for Prototype~1 and 12.33~dB for Prototype~2, as seen in Table~\ref{tab:processing_ablations}. Drift compensation is therefore crucial to the accuracy achieved for both prototypes.
\par\endgroup

\begingroup
\emph{Measurement weighting:} Removing the error-variance weights from initialization, refinement, and validation yields $\zeta_{\mathrm S}=21.44\,\mathrm{dB}$ for Prototype~1 and 20.64~dB for Prototype~2. These are decreases of 3.77 and 3.27~dB, respectively, relative to the complete Virtual VNA~4.0. Removing weighting gives the smallest decrease in $\zeta_{\mathrm S}$ among the three methodological ablations in Table~\ref{tab:processing_ablations}. The TARC RMS errors increase from 0.05--0.08~dB to 0.10--0.13~dB across both prototypes and excitation choices.
\par\endgroup

\begingroup
\emph{Informed initialization:} {\color{black}We omit the additional initialization from neighboring frequencies and replace the seven algebraic initializations with seven fixed complex symmetric matrices} drawn from Gaussian entries and scaled to satisfy passivity{\color{black}. We obtain} {\color{black}$\zeta_{\mathrm S}=-2.34\,\mathrm{dB}$} for Prototype~1 and \textminus{}0.25~dB for Prototype~2. The TARC RMS errors range from 1.89 to {\color{black}3.03~dB} across the prototypes and excitation choices. This comparison illustrates the risk that gradient-based refinement converges to poor local optima, highlighting the value of our initialization procedure in avoiding such outcomes.
\par\endgroup

\subsection{Measurement Budget and Added {\color{black}Synthetic} Noise}
\label{subsec:budget}

\begingroup
Finally, we assess how the accuracy of the Virtual VNA~4.0 depends on the number of acquired random TLN configurations and the strength of synthetically added measurement noise.
\par\endgroup

\begin{figure}[!t]
\centering
\includegraphics[scale=1.0]{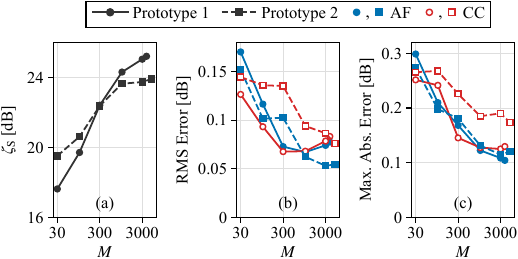}
\caption{Dependence of virtual VNA accuracy on the number $M$ of acquired random TLN
configurations for both prototypes at 2.245~GHz, with $N_{\mathrm{A}}=4$:
(a) scattering-matrix reconstruction quality $\zeta_{\mathrm{S}}$, (b) TARC RMS error,
and (c) maximum absolute TARC error. We use 103 and 169 structured TLN
configurations for Prototype~1 and Prototype~2, respectively. The random
subsets are nested as $M$ increases; the count $M$ includes configurations
reserved for validation.}
\label{fig:measurement-budget}
\end{figure}

\begingroup
\emph{Measurement budget:} Starting from the complete measured datasets, we decrease the number $M$ of retained random TLN configurations while keeping all structured and monitoring measurements. Each smaller set contains only configurations from the larger sets. The count $M$ includes validation configurations, which we use to retain the estimate with the lowest weighted validation error in each refinement stage and to select the final candidate. At $M=1000$, we obtain $\zeta_{\mathrm S}=24.30\,\mathrm{dB}$ for Prototype~1 and 23.64~dB for Prototype~2 in Fig.~\ref{fig:measurement-budget}, with all four TARC RMS errors below 0.1~dB. For Prototype~2, $\zeta_{\mathrm S}$ approaches a plateau above $M=1000$, gaining only 0.27~dB by $M=5000$. For Prototype~1, it still gains 0.90~dB between $M=1000$ and $M=3777$, without an equally clear plateau over the range considered. For Prototype~1, the TARC RMS errors increase slightly above $M=1000$ even though $\zeta_{\mathrm S}$ continues to improve.
\par\endgroup

\begin{figure}[!t]
\centering
\includegraphics[scale=1.0]{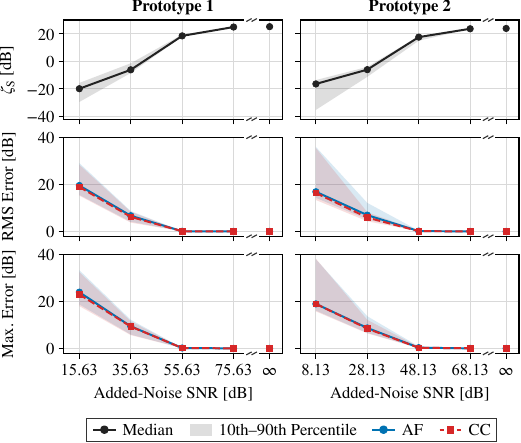}
\caption{Accuracy of the virtual VNA under synthetically added measurement noise for both prototypes at 2.245~GHz, with $N_{\mathrm{A}}=4$ (top: $\zeta_{\mathrm{S}}$; middle: RMS TARC error; bottom: maximum absolute TARC error). We display medians (curves) and 10th--90th percentiles (shading) over 30 realizations.}
\label{fig:measurement-noise-ablation}
\end{figure}

\begingroup
\emph{Added synthetic noise:} We add independent circular complex Gaussian noise to the raw scattering coefficients measured at the VNA ports for the structured and random TLN configurations and to the repeated monitoring measurements. We define the added-noise SNR as $10\log_{10}(P_{\mathrm{raw}}/\sigma^2)$, where $P_{\mathrm{raw}}$ is the fixed mean squared magnitude of the original raw training coefficients retained for estimation and $\sigma^2$ is the added noise power per complex coefficient. Each realization retains the noise already present in the original experimental measurements; an infinite added-noise SNR thus corresponds to the original experimental data without synthetic noise. For each of the four considered added-noise levels, we independently repeat the complete processing procedure of the Virtual VNA~4.0 for 30 noise realizations: we refit drift correction, re-estimate the error-variance weights, and repeat initialization, refinement, and validation selection for each realization. At added-noise SNRs of 75.63~dB for Prototype~1 and 68.13~dB for Prototype~2 in Fig.~\ref{fig:measurement-noise-ablation}, median $\zeta_{\mathrm S}$ differs from the original result by less than 0.3~dB. For Prototype~1, the median falls to {\color{black}18.51~dB} at an added-noise SNR of 55.63~dB; for Prototype~2, it falls to {\color{black}17.60~dB} at an added-noise SNR of 48.13~dB. At added-noise SNRs of 35.63~dB for Prototype~1 and 28.13~dB for Prototype~2, {\color{black}the} four median TARC RMS errors {\color{black}range} {\color{black}from} {\color{black}5.93} {\color{black}to} {\color{black}6.95~dB}, showing that the Virtual VNA~4.0 is sensitive to added measurement noise.
\par\endgroup

\section{Conclusion}
\label{sec:conclusion}
\begingroup
To summarize, we introduced the Virtual VNA~4.0 with four signal-processing advances: {\color{black}(i) }FI-based design of the DUT--V2NA connection pattern, {\color{black}(ii) }drift monitoring and compensation, {\color{black}(iii) }error-variance weighting, and {\color{black}(iv) }{\color{black}initialization} {\color{black}from} {\color{black}structured} {\color{black}measurements} {\color{black}and} {\color{black}estimates at neighboring frequency points} followed by damped Gauss--Newton refinement. Using a four-port VNA, we characterized two modern antenna array prototypes with 16 and 20 S-band ports for satellite communications. We predicted the TARC with RMS errors below 0.10~dB at 2.245~GHz for both prototypes, demonstrating the technique's practical value. {\color{black}Across the 21 measured frequency points,} {\color{black}the} {\color{black}TARC} {\color{black}RMS} {\color{black}errors} {\color{black}remain} {\color{black}below} {\color{black}0.28~dB} {\color{black}for} {\color{black}both} {\color{black}prototypes.}

Looking forward, future work can {\color{black}further} exploit correlations between frequency points {\color{black}by} {\color{black}jointly} {\color{black}estimating} the {\color{black}DUT} scattering {\color{black}matrices} across frequencies. Moreover, TLN configurations can be selected adaptively based on already acquired measurements, with the aim of reducing the number of measured TLN configurations for a prescribed reconstruction accuracy.
\par\endgroup

\appendices
\section{\texorpdfstring{Measurement of the\\*Ground-Truth Scattering Matrices}{Measurement of the Ground-Truth Scattering Matrices}}
\label{app:ground-truth}
\suppressfloats[t]

Following~\cite{Chien2023Covering}, we measure each ground-truth scattering matrix using overlapping eight-port VNA connection patterns, with unused DUT ports terminated by matched loads (50~{\fontencoding{U}\fontfamily{psy}\selectfont\symbol{87}}). At each frequency, we average the complex observations of each scattering coefficient across overlapping patterns within a given pass; we keep the two passes strictly separate. Together, the patterns contain every pair of DUT ports, forming a covering design equivalently described through a complementary Tur\'an system~\cite{Chien2023Covering}. The covering number $C(N,N_{\mathrm{GT}},t_{\mathrm{cov}})$ is the smallest number of $N_{\mathrm{GT}}$-port patterns covering every $t_{\mathrm{cov}}$-port subset of an $N$-port DUT~\cite{Chien2023Covering}. Here, $N_{\mathrm{GT}}=8$ and $t_{\mathrm{cov}}=2$. We use the minimum numbers of patterns, $C(16,8,2)=6$ and $C(20,8,2)=9$, for Prototypes~1 and~2, respectively~\cite{GordonStinsonCoverings}.

\begin{figure}[t]
\centering
\includegraphics[scale=1.07176]{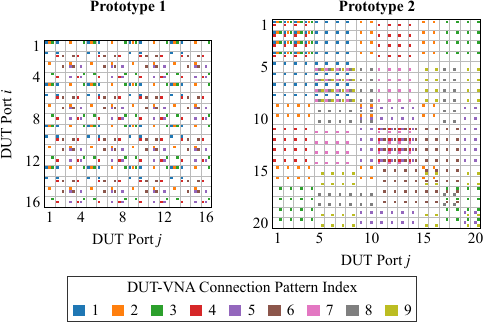}
\par\noindent\makebox[\columnwidth][l]{\hspace*{0.269342226pt}%
\begin{minipage}{\dimexpr\columnwidth-0.269342226pt\relax}
\caption{Coverage of the DUT scattering matrices by eight-port VNA connection patterns. Each cell represents $S_{ij}$. Colored squares identify the connection patterns in which ports $i$ and $j$ are simultaneously connected to the VNA; multiple squares denote overlapping coverage. Six and nine patterns cover all coefficients of Prototypes~1 and~2, respectively. Their acquisition orders require 20 and 32 VNA-cable reconnections, respectively, excluding the initial eight connections and matched-load relocations.}
\label{fig:gt-patterns}
\end{minipage}}
\end{figure}

We first fixed an explicit minimum-size covering for each prototype. For Prototype~1, we formed the four port groups $\{\chi ,\chi +4,\chi +8,\chi +12\}$, with $\chi =1,\ldots,4$, and used all six pairs of groups. For Prototype~2, we formed ten adjacent port pairs and used nine patterns, each joining four of these pairs, that collectively cover every pair of groups. These deterministic constructions define the patterns shown in Fig.~\ref{fig:gt-patterns}. Other minimum-size coverings are possible.

Compared with~\cite{Chien2023Covering}, we additionally account for the required manual reconnections when choosing the pattern order. We keep each chosen minimum-size covering fixed and optimize the order of its DUT-to-VNA connection patterns. For $H$ connection patterns, let $\mathcal{B}_\eta $ contain the eight DUT ports in the $\eta $th pattern, with $\eta =1,\ldots,H$. Ports common to successive patterns do not require a manual reconnection. One reconnection moves one cable between DUT ports, so the total number of required reconnections is
\begin{equation}
R=\sum_{\eta =1}^{H-1}\left(8-|\mathcal{B}_\eta \cap\mathcal{B}_{\eta +1}|\right),
\label{eq:gt-reconnections}
\end{equation}
where $\cap$ denotes set intersection, and $|\mathcal{B}_\eta \cap\mathcal{B}_{\eta +1}|$ is the number of DUT ports that are both in $\mathcal{B}_\eta $ and $\mathcal{B}_{\eta +1}$. We exclude the initial connections from the definition of $R$ because every order requires the same eight VNA connections. We also do not count the relocation of matched loads in the definition of $R$, since including these moves would simply double $R$ without changing the optimal order.

For Prototype~1, we evaluated the $6!$ possible orders by direct enumeration. For Prototype~2, we used subset dynamic programming~\cite{HeldKarp1962} to reuse partial results across its larger set of $9!$ possible orders: partial sequences are grouped by the patterns already used, the last pattern, and the accumulated reconnection count, then extended one pattern at a time. This determines exactly how many possible orders require each total number of reconnections $R$. The resulting statistics are summarized in Table~\ref{tab:gt-ordering}: the same six or nine connection patterns of a given minimum-size covering can require substantially different numbers of manual reconnections. Our measurement sequences, shown in Fig.~\ref{fig:gt-patterns}, attain the minima listed in Table~\ref{tab:gt-ordering}, with four cable moves at every transition.

\begin{table}[!ht]
\caption{Required Manual Reconnections Over All Possible Orders of Each Chosen Set of Connection Patterns}
\label{tab:gt-ordering}
\centering
\footnotesize
\setlength{\tabcolsep}{3pt}
\begin{tabular}{lrrrrr}
\hline
 & \multicolumn{1}{c}{Number of} & \multicolumn{4}{c}{Required Manual Reconnections}\\
DUT & \multicolumn{1}{c}{Possible Orders} & \multicolumn{1}{c}{Minimum} & \multicolumn{1}{c}{Maximum} & \multicolumn{1}{c}{Median} & \multicolumn{1}{c}{Std. Dev.}\\
\hline
Prototype 1 & 720 & 20 & 32 & 24 & 3.58\\
Prototype 2 & 362880 & 32 & 60 & 42 & 4.11\\
\hline
\end{tabular}
\end{table}

In hindsight, we note that one can optimize both the covering and its order. Our retrospective mixed-integer optimization with HiGHS~\cite{HuangfuHall2018} considers all coverings and their orders with $H=6$ for Prototype~1 and $H=9$ for Prototype~2. It establishes global minima of $R=19$ and $R=32$, respectively: feasible solutions match the solver's lower bounds, with zero optimality gaps. Joint optimization could therefore save one reconnection for Prototype~1; our measured sequence for Prototype~2 already attains the global minimum.

\section{Analytical Jacobian Expression}
\label{app:fi_jacobian}

We derive $\mathbf J_{\pi,\nu}$ from (\ref{eq:forward_model}) in two steps. We first express the differential of $\boldsymbol\Omega_\nu$ in terms of $\mathrm d\mathbf S$; then, we obtain the Jacobian entries by varying one independent DUT scattering coefficient at a time, taking the DUT's reciprocity into account.

We begin by defining an auxiliary matrix:
\begin{equation}
\mathbf R_{\mathrm L,\nu}\triangleq\left(\mathbf I_{|\mathcal S_\nu|}-\mathbf S_{\mathrm L,\nu}\mathbf S_{\mathcal S_\nu\mathcal S_\nu}\right)^{-1}\mathbf S_{\mathrm L,\nu}\in\mathbb C^{|\mathcal S_\nu|\times|\mathcal S_\nu|}.
\label{eq:fi_appendix_resolvent}
\end{equation}
Reciprocity of the DUT and TLN imposes $\mathbf R_{\mathrm L,\nu}=\mathbf R_{\mathrm L,\nu}^{\mathsf T}$. Using (\ref{eq:fi_appendix_resolvent}), we can rewrite (\ref{eq:forward_model}) as $\boldsymbol\Omega_\nu=\mathbf S_{\mathcal A_\nu\mathcal A_\nu}+\mathbf S_{\mathcal A_\nu\mathcal S_\nu}\mathbf R_{\mathrm L,\nu}\mathbf S_{\mathcal S_\nu\mathcal A_\nu}$.

We now differentiate $\mathbf R_{\mathrm L,\nu}$ with respect to the DUT's scattering coefficients, holding $\mathbf S_{\mathrm L,\nu}$ constant for a given TLN configuration $\nu$. Applying the differential rule for a matrix inverse~\cite{Hjorungnes2007MatrixDifferentiation}, we obtain
\begin{equation}
\mathrm d\mathbf R_{\mathrm L,\nu}=\mathbf R_{\mathrm L,\nu}(\mathrm d\mathbf S_{\mathcal S_\nu\mathcal S_\nu})\mathbf R_{\mathrm L,\nu}.
\label{eq:fi_appendix_resolvent_differential}
\end{equation}
Using this differential and applying the product rule to $\boldsymbol\Omega_\nu$ yields
\begin{equation}
\begin{alignedat}{2}
\mathrm d\boldsymbol\Omega_\nu={}&\mathrm d\mathbf S_{\mathcal A_\nu\mathcal A_\nu}&{}+{}&(\mathrm d\mathbf S_{\mathcal A_\nu\mathcal S_\nu})\mathbf R_{\mathrm L,\nu}\mathbf S_{\mathcal S_\nu\mathcal A_\nu}\\
&&{}+{}&\mathbf S_{\mathcal A_\nu\mathcal S_\nu}\mathbf R_{\mathrm L,\nu}(\mathrm d\mathbf S_{\mathcal S_\nu\mathcal A_\nu})\\
&&{}+{}&\mathbf S_{\mathcal A_\nu\mathcal S_\nu}\mathbf R_{\mathrm L,\nu}(\mathrm d\mathbf S_{\mathcal S_\nu\mathcal S_\nu})\mathbf R_{\mathrm L,\nu}\mathbf S_{\mathcal S_\nu\mathcal A_\nu}.
\end{alignedat}
\label{eq:fi_appendix_block_differential}
\end{equation}
We next factor (\ref{eq:fi_appendix_block_differential}) as
\begin{equation}
\mathrm d\boldsymbol\Omega_\nu=\mathbf V_{\pi,\nu}(\mathrm d\mathbf S)\mathbf V_{\pi,\nu}^{\mathsf T},
\label{eq:fi_appendix_full_differential}
\end{equation}
where
\begin{equation}
\mathbf V_{\pi,\nu}\triangleq\mathbf E_{\mathcal A_\nu}+\mathbf S_{\mathcal A_\nu\mathcal S_\nu}\mathbf R_{\mathrm L,\nu}\mathbf E_{\mathcal S_\nu}\in\mathbb C^{|\mathcal A_\nu|\times N},
\label{eq:fi_effective_coupling}
\end{equation}
and the row selectors $\mathbf E_{\mathcal A_\nu}\in\{0,1\}^{|\mathcal A_\nu|\times N}$ and $\mathbf E_{\mathcal S_\nu}\in\{0,1\}^{|\mathcal S_\nu|\times N}$ consist of the rows of $\mathbf I_N$ indexed by the ordered sets $\mathcal A_\nu$ and $\mathcal S_\nu$, respectively. The factorization in (\ref{eq:fi_appendix_full_differential}) uses $\mathbf S_{\mathcal S_\nu\mathcal A_\nu}=\mathbf S_{\mathcal A_\nu\mathcal S_\nu}^{\mathsf T}$ and $\mathbf R_{\mathrm L,\nu}^{\mathsf T}=\mathbf R_{\mathrm L,\nu}$.
We now vary one independent DUT scattering coefficient $S_{ij}=[\mathbf S]_{ij}$, with $1\leq i\leq j\leq N$, at a time. Let $1\leq a\leq b\leq|\mathcal A_\nu|$ index the upper-triangular entries of $\boldsymbol\Omega_\nu$. For $i<j$, reciprocity imposes $\mathrm dS_{ji}=\mathrm dS_{ij}$, and all other entries of $\mathrm d\mathbf S$ vanish. Expanding entry $(a,b)$ of (\ref{eq:fi_appendix_full_differential}), using $[\mathbf V_{\pi,\nu}^{\mathsf T}]_{jb}=[\mathbf V_{\pi,\nu}]_{bj}$, gives
\begin{equation}
[\mathrm d\boldsymbol\Omega_\nu]_{ab}=\bigl([\mathbf V_{\pi,\nu}]_{ai}[\mathbf V_{\pi,\nu}]_{bj}+[\mathbf V_{\pi,\nu}]_{aj}[\mathbf V_{\pi,\nu}]_{bi}\bigr)\,\mathrm dS_{ij}.
\label{eq:fi_appendix_coefficient_expansion}
\end{equation}
By definition of the partial derivative,
\begin{equation}
[\mathrm d\boldsymbol\Omega_\nu]_{ab}=\frac{\partial[\boldsymbol\Omega_\nu]_{ab}}{\partial S_{ij}}\,\mathrm dS_{ij},
\label{eq:fi_appendix_single_coefficient_differential}
\end{equation}
where we hold all other independent DUT scattering coefficients fixed. For $i<j$, we compare (\ref{eq:fi_appendix_coefficient_expansion}) with (\ref{eq:fi_appendix_single_coefficient_differential}) and obtain
\begin{equation}
\frac{\partial[\boldsymbol\Omega_\nu]_{ab}}{\partial S_{ij}}=[\mathbf V_{\pi,\nu}]_{ai}[\mathbf V_{\pi,\nu}]_{bj}+[\mathbf V_{\pi,\nu}]_{aj}[\mathbf V_{\pi,\nu}]_{bi}.
\label{eq:fi_appendix_offdiagonal_derivative}
\end{equation}
For $i=j$, only entry $(i,i)$ of $\mathrm d\mathbf S$ is nonzero. Substituting this variation into (\ref{eq:fi_appendix_full_differential}) gives
\begin{equation}
\frac{\partial[\boldsymbol\Omega_\nu]_{ab}}{\partial S_{ii}}=[\mathbf V_{\pi,\nu}]_{ai}[\mathbf V_{\pi,\nu}]_{bi}.
\label{eq:fi_appendix_diagonal_derivative}
\end{equation}

Finally, we label the rows of $\mathbf J_{\pi,\nu}$ by $(a,b)$ in $\boldsymbol\Omega_\nu$ and its columns by $(i,j)$ in $\mathbf S$, retaining the ordering used for $\boldsymbol\omega_{\pi,\nu}$ and $\mathbf s$. The resulting entries are
\begin{equation}
\begin{aligned}
&[\mathbf J_{\pi,\nu}]_{(a,b),(i,j)}=\frac{\partial[\boldsymbol\Omega_\nu]_{ab}}{\partial S_{ij}}=\\
&[\mathbf V_{\pi,\nu}]_{ai}[\mathbf V_{\pi,\nu}]_{bj}+(1-\delta^{\mathrm K}_{ij})[\mathbf V_{\pi,\nu}]_{aj}[\mathbf V_{\pi,\nu}]_{bi},
\end{aligned}
\label{eq:fi_jacobian_entries}
\end{equation}
where $\delta^{\mathrm K}_{ij}$ is the Kronecker delta. The factor $1-\delta^{\mathrm K}_{ij}$ suppresses the duplicate contribution for a reflection coefficient.

\section*{Acknowledgment}
The authors acknowledge the use of IETR's QOSC test facility, which is part of the CNRS RF-Net network, and the MIDAS infrastructure at Aalto University's School of Electrical Engineering. Moreover, the authors thank Dr. R. Di Bari of the European Space Agency for lending the antenna array used as Prototype~1.

\begingroup
\let\VNAoriginalbibitem\bibitem
\def\VNApendingreference{RasanenPrototype2TBD}
\def\VNAnewopticskeys{Bouchet2021MaximumInformation,GutierrezCuevas2024TensorWavefront,Feldman2025FourierScatterometry,Feldman2026WavefrontSelective,Verreussel2026Multiparameter,Kienesberger2026MetaImagers}
\makeatletter
\def\bibitem#1{\par\color{black}\def\VNAcurrentreference{#1}%
\ifx\VNAcurrentreference\VNApendingreference\color{black}\fi
\@for\VNAopticsreference:=\VNAnewopticskeys\do{%
\ifx\VNAcurrentreference\VNAopticsreference\color{black}\fi}%
\VNAoriginalbibitem{#1}}
\makeatother

\endgroup

\end{document}